\documentclass[twocolumn,superscriptaddress,amsmath,amssymb]{revtex4-2}

\usepackage{amssymb}
\usepackage{graphicx}
\usepackage{tabularx}
\usepackage{bm}
\usepackage{epsfig}
\usepackage{graphicx}
\usepackage[ansinew]{inputenc}
\usepackage{xcolor}
\usepackage[normalem]{ulem}
\usepackage{makecell}
\usepackage{booktabs}

\begin{document}

\title{The impact of electron doping on the magnetotransport of half-metallic Ca$_{2-x}$La$_x$MnRuO$_6$ double-perovskites}

\author{A. G. Silva}
\affiliation{Instituto de F\'{\i}sica, Universidade Federal de Goi\'{a}s, 74001-970, Goi\^{a}nia, GO, Brazil}

\author{L. S. I. Veiga}
\affiliation{Diamond Light Source, Chilton, Didcot, Oxfordshire, OX11 0DE, United Kingdom}

\author{M. Delgado-Jaime}
\affiliation{Department of Chemistry, University of Guadalajara, Guadalajara, Jalisco 44430, Mexico}

\author{H. V. S. Pessoni}
\affiliation{Instituto de F\'{\i}sica, Universidade Federal de Goi\'{a}s, 74001-970, Goi\^{a}nia, GO, Brazil}

\author{M. Boldrin}
\affiliation{Instituto de F\'{\i}sica, Universidade Federal de Goi\'{a}s, 74001-970, Goi\^{a}nia, GO, Brazil}

\author{M. R. Soares}
\affiliation{Instituto de F\'{\i}sica, Universidade Federal de Goi\'{a}s, 74001-970, Goi\^{a}nia, GO, Brazil}

\author{K. Alc\^{a}ntara}
\affiliation{Instituto de F\'{\i}sica ``Gleb Wataghin", UNICAMP, 13083-859, Campinas, SP, Brazil}

\author{E. Granado}
\affiliation{Instituto de F\'{\i}sica ``Gleb Wataghin", UNICAMP, 13083-859, Campinas, SP, Brazil}

\author{A. R. C. Gonzaga}
\affiliation{Centro Brasileiro de Pesquisas F\'{\i}sicas, 22290-180, Rio de Janeiro, RJ, Brazil}

\author{E. M. Bittar}
\affiliation{Centro Brasileiro de Pesquisas F\'{\i}sicas, 22290-180, Rio de Janeiro, RJ, Brazil}

\author{R. B. Pontes}
\email{pontes@ufg.br}
\affiliation{Instituto de F\'{\i}sica, Universidade Federal de Goi\'{a}s, 74001-970, Goi\^{a}nia, GO, Brazil}

\author{L. Bufai\c{c}al}
\email{lbufaical@ufg.br}
\affiliation{Instituto de F\'{\i}sica, Universidade Federal de Goi\'{a}s, 74001-970, Goi\^{a}nia, GO, Brazil}

\date{\today}

\begin{abstract}

We present a comprehensive investigation of the structural, electronic, and magnetic properties of the Ca$_{2-x}$La$_x$MnRuO$_6$ ($x$ = 0, 0.5, 1.0) double perovskites. Ca$_2$MnRuO$_6$ exhibits half-metallic behavior, in which antiferromagnetic coupling between Mn and Ru gives rise to ferrimagnetism below 206 K, while electrical transport measurements reveal intergrain tunneling magnetoresistance. Substitution of 25\% of Ca$^{2+}$ with La$^{3+}$ primarily increases the electronic occupation of the Mn 3$d$ states, resulting in a remarkable enhancement of $T_C$ while preserving full spin polarization. Further electron doping increases the occupation of Mn 3$d$ states but leads to a significant reduction in $T_C$ and the suppression of spin-polarized conductivity. Consequently, CaLaMnRuO$_6$ transitions into a non-half-metallic state with narrow-gap insulating behavior. Our results indicate that, despite carrier injection into the transition-metal sublattices, La substitution drives a crossover from a wide-bandwidth to a narrow-bandwidth regime. This behavior highlights the crucial role of Mn $e_g$--Ru $t_{2g}$ orbital hybridization in determining the magnetotransport response and Fermi-level spin polarization across this series.

\end{abstract}

\maketitle

\section{Introduction}

Owing to the strong correlation among their structural, electronic, and magnetic properties, transition-metal (TM) oxides represent a versatile platform for investigating magnetic-field (H)-induced changes in charge carrier mobility. For instance, Fe$_3$O$_4$, one of the earliest known magnetic oxides, exhibits low-field tunneling magnetoresistance \cite{Parker}. CrO$_2$ also shows low-field magnetoresistance below its high Curie temperature ($T_C$) of $\sim$395 K, although this effect is negligible when the compound is in single-crystalline form \cite{Yuan}. However, when processed into powders, cold-pressed pellets, or composites with insulating barriers, substantial magnetoresistance can be achieved \cite{Beliayev}. Another binary compound that has drawn long-standing interest is VO$_2$, whose near-room-temperature metal-insulator transition can be tuned significantly via doping or buffer-layer engineering in thin films \cite{Zzaman,Nagaphani}. Among ternary oxides, Mn-based perovskites are the most widely studied due to their colossal magnetoresistance \cite{Salamon,Kumari,Singh2}.

Additional complexity, and often non-conventional physics, emerges when two distinct TMs are present in the perovskite lattice, leading to the so-called double-perovskite (DP) structure. This class of materials attracted widespread attention following the discovery of half-metallicity and above-room-temperature magnetic ordering in A$_2$Fe(Mo,Re)O$_6$ systems (A = Ba,Ca,Sr) \cite{Serrate,Tokura,Kobayashi,Tang}, rendering them promising candidates for spintronic devices. These materials have driven extensive research in the field of half-metals (HM), where new compounds are continuously predicted theoretically \cite{Ghosh} and synthesized experimentally \cite{Liu} to improve performance. Regarding technological applications, a drawback of these HM DPs is intrinsic anti-site disorder (ASD) at the TM sites, corresponding to permutation between some of these ions along the lattice. Because short-range Fe-Fe interactions induced by ASD are antiferromagnetic (AFM), this disorder inevitably disrupts long-range magnetic order and suppresses charge-carrier spin polarization.

An alternative strategy to overcome this obstacle is designing materials in which ASD is not detrimental to magnetic percolation and spin-polarization at the Fermi level. Recently, we demonstrated that Ca$_{1.5}$La$_{0.5}$MnRuO$_6$, despite severe ASD at the Mn/Ru  site, is a near-room-temperature ferrimagnetic (FIM) material displaying full spin polarization, in which the ferromagnetic (FM) character of the ASD-induced Mn-Mn and Ru-Ru short-range interactions provides a feasible pathway for spin-preserved electrical conductivity \cite{PRB2024}. However, key details regarding the microscopic mechanism responsible for its magnetotransport properties are still missing. This is mostly related to the elusive exchange interactions between Mn and Ru in perovskites. Some studies attribute the magnetic properties of these materials to the extended and delocalized nature of Ru 4$d$ $e_g$ orbitals, thereby allowing their FM coupling with Mn 3$d$ $e_g$ states \cite{Granado,Lu}. Other studies argue that Mn $t_{2g}$-Ru $t_{2g}$ coupling is responsible for the FM characteristics of MnRu-based perovskites \cite{Pi,Du}. On the other hand, some researchers argue that Mn $t_{2g}$-Ru $t_{2g}$ coupling is AFM, resulting in FIM behavior \cite{Ramesha}, while other works suggest that Mn $e_{g}$-Ru $t_{2g}$ is the most important pathway of orbital hybridization \cite{Woodward,Mishra}. Part of the difficulty encountered in gaining a deeper understanding of these materials stems from the fact that it remains unclear whether spin-orbit coupling (SOC) in Ru is strong enough to significantly split its $t_{2g}$ orbitals, with some studies accounting for this degeneracy lifting \cite{Harano}, whereas others neglect it.

The controversy regarding TM exchange coupling is not restricted to $\text{Mn/Ru}$-based perovskites, since the electronic and magnetic structures of half-metals can be rather complex, particularly when accounting for partial ionic substitution, interface effects, disorder, and defects. Because exchange coupling directly dictates charge-carrier spin polarization, its elucidation is of primary importance, often requiring the use of element-sensitive techniques that access its electronic and magnetic structures, such as x-ray absorption spectroscopy (XAS) and x-ray magnetic circular dichroism (XMCD) \cite{Harano,Shibata,Jena,Asakura}. For instance, early works interpreted the macroscopic magnetic features of the HM Sr$_2$FeMoO$_6$ as resulting from FM interactions \cite{Martinez}, whereas a later XMCD study revealed AFM coupling between Fe and Mo \cite{Besse}.

Furthermore, the feasible use of MnRu-based HM in new technologies requires more robust room-temperature magnetic and half-metallic properties than those observed for materials reported to date. These goals can only be achieved by the development and thorough investigation of new, similar compounds. Therefore, here we report a systematic study on the Ca$_{2-x}$La$_x$MnRuO$_6$ ($x$ = 0, 0.5, and 1.0) series, introducing La$^{3+}$ substitution as a strategy to simultaneously induce electron doping at the Mn/Ru levels and modulate the Mn--O--Ru bond geometry. By combining density functional theory (DFT) \textit{ab initio} calculations with a suite of experimental techniques, including XAS, XMCD and related multiplet calculations we track how carrier injection modifies magnetotransport behavior and settles the debate on Mn-Ru orbital hybridization pathways across the series. Some results for Ca$_{1.5}$La$_{0.5}$MnRuO$_6$ previously published in Ref. \cite{PRB2024} are included here for completeness.

\section{Materials and methods}

The $x$ = 0, 0.5 and 1.0 compositions of the Ca$_{2-x}$La$_x$MnRuO$_6$ series were synthesized in polycrystalline form by conventional solid-state reaction. Stoichiometric amounts of CaO, La$_2$O$_3$, Mn$_2$O$_3$ and RuO$_2$ were mixed and heated at $1100^{\circ}$C for 36 hours in air. Then, each material was ground and heated at $1350^{\circ}$C for 48 hours, with intermediate grinding and pelletizing. The x-ray powder diffraction (XRD) data were acquired at room temperature with Cu $K{\alpha}$ radiation over the angular range $10^{\circ}\leq2\theta\leq90^{\circ}$, with a 2${\theta}$ step size of 0.01$^{\circ}$. The crystal structures were investigated by Rietveld refinement using the GSAS software and its graphical interface program \cite{GSAS}.

The morphology, particle sizes, and crystallinity of the samples were analyzed using a JEOL Transmission Electron Microscope (TEM) (model JEM 2100) operating at 200 kV. Powder from each sample was dispersed in 3 mL of n-propanol and sonicated for 5 min. Droplets of these dispersions were placed on a copper grid coated with parlodion and carbon films and dried in air.

The XAS and XMCD data were collected around the Mn $L_{2,3}$ and Ru $M_{2,3}$-edges at beamline I06 at Diamond Light Source. For these experiments, powdered fractions of each sample were spread on conductive carbon tapes and measured in total electron yield (TEY). For XMCD, the samples were cooled to 2 K, and an external magnetic field of $\pm$ 6 T was applied along the beam axis. The Mn $L_{2,3}$ XMCD spectra were simulated within charge-transfer multiplet calculations. Further details of the calculations can be found in the Supplementary Material (SM).

The DC magnetization and electrical transport measurements were performed using a Quantum Design Physical Property Measurement System (PPMS). The magnetization as a function of magnetic field [$M(H)$] curves were measured after zero-field cooling (ZFC) the sample, while the magnetization as a function of temperature [$M(T)$] curves were measured in both ZFC and field-cooled (FC) modes. The electrical transport measurements were performed using platinum wires and silver paste for the contacts in a four-contact configuration.

Spin-polarized DFT calculations were carried out within the projector augmented-wave (PAW) formalism \cite{Hohenberg,Kohn,Jones2015}, as implemented in the Vienna \textit{Ab initio} Simulation Package (VASP) \cite{Kresse,Kresse2,Kresse3}. Exchange-correlation effects were described within the generalized gradient approximation (GGA) using the Perdew-Burke-Ernzerhof (PBE) functional \cite{Perdew}. A plane-wave kinetic-energy cutoff of 500~eV was employed throughout. The PAW datasets were taken from the VASP distribution, with valence configurations of $5s^25p^65d^16s^2$, $3s^23p^64s^2$, $3d^64s^1$, $4d^75s^1$, and $2s^22p^4$ for La, Ca$_{\mathrm{sv}}$, Mn, Ru, and O, respectively. The Brillouin zone was sampled using a $6\times6\times6$ Monkhorst-Pack  $k$-point mesh \cite{Monkhorst}. The electronic self-consistent cycle was converged to an energy tolerance of $10^{-6}$~eV. Both the lattice parameters and internal atomic coordinates were fully relaxed until the residual forces on every atom were below $0.01$~eV/\AA.

To investigate the $x$ = 0, 0.5 and 1.0 composition of the Ca$_{2-x}$La$_x$MnRuO$_{6}$ series, chemical disorder associated with the Ca/La and Mn/Ru sublattices was modeled using the special quasirandom structure (SQS) approach \cite{Wei}, with configurations generated using the \textit{gensqs} code of the Alloy Theoretic Automated Toolkit (ATAT) \cite{Walle,Walle2009}. The SQS configurations were constructed to reproduce the correlation functions of an ideally random distribution of Ca and La over the corresponding crystallographic sublattice.  The SQS supercells employed in this work contained 80 atoms
(eight formula units), following the computational strategy previously adopted for Ca$_2$MnRuO$_6$ and Ca$_{1.5}$La$_{0.5}$MnRuO$_6$ \cite{PRB2024,Mishra}. This supercell size provides a compromise between the statistical representation of local chemical environments and the computational cost associated with the full structural
relaxation of different magnetic configurations. Although finite-size effects and configurational variability may affect fine features of the electronic structure, the use of a common supercell size provides a consistent framework for comparing the investigated compositions.

Five distinct collinear magnetic configurations, defined by the relative orientations of the Mn and Ru magnetic moments, were considered for each composition. Each magnetic configuration was independently relaxed with respect to both the lattice parameters and all internal atomic coordinates. The relative stability of the magnetic states was assessed from their fully relaxed total energies.

The electronic correlations associated with the localized Mn and Ru $d$ states were treated within the DFT+$U$ approach \cite{Anisimov}, using the rotationally invariant formulation of Dudarev \textit{et al.} \cite{Dudarev}. In this formulation, the on-site interaction is described by the effective Hubbard parameter $U_{eff} = U-J$, where $U$ and $J$ denote the on-site Coulomb and exchange parameters, respectively. We employed $U_{\mathrm{eff}} = 3.20$~eV for Mn and $U_{\mathrm{eff}} = 2.20$~eV for Ru, guided by the values
reported by Mishra et al. \cite{Mishra} for Ca$_2$MnRuO$_6$, which were established through comparison with experimental valence-band photoemission spectra of the closely related Sr$_2$MnRuO$_6$ compound. Those authors also reported qualitatively similar results over a broad range of effective Hubbard parameters. In the present work, the same $U_{\mathrm{eff}}$ values were retained for all compositions and magnetic configurations to establish a consistent computational framework for assessing the doping-induced evolution of the electronic and magnetic properties. Local spin magnetic moments were obtained from the PAW-based site projections of the spin density, whereas the net spin magnetic moment was determined by integrating the spin magnetization over the entire supercell. All calculations were performed within a collinear spin-polarized framework without spin--orbit coupling and without constraining the total spin magnetization.

\section{Results and discussion}

\begin{figure}
\begin{center}
\includegraphics[width=0.5 \textwidth]{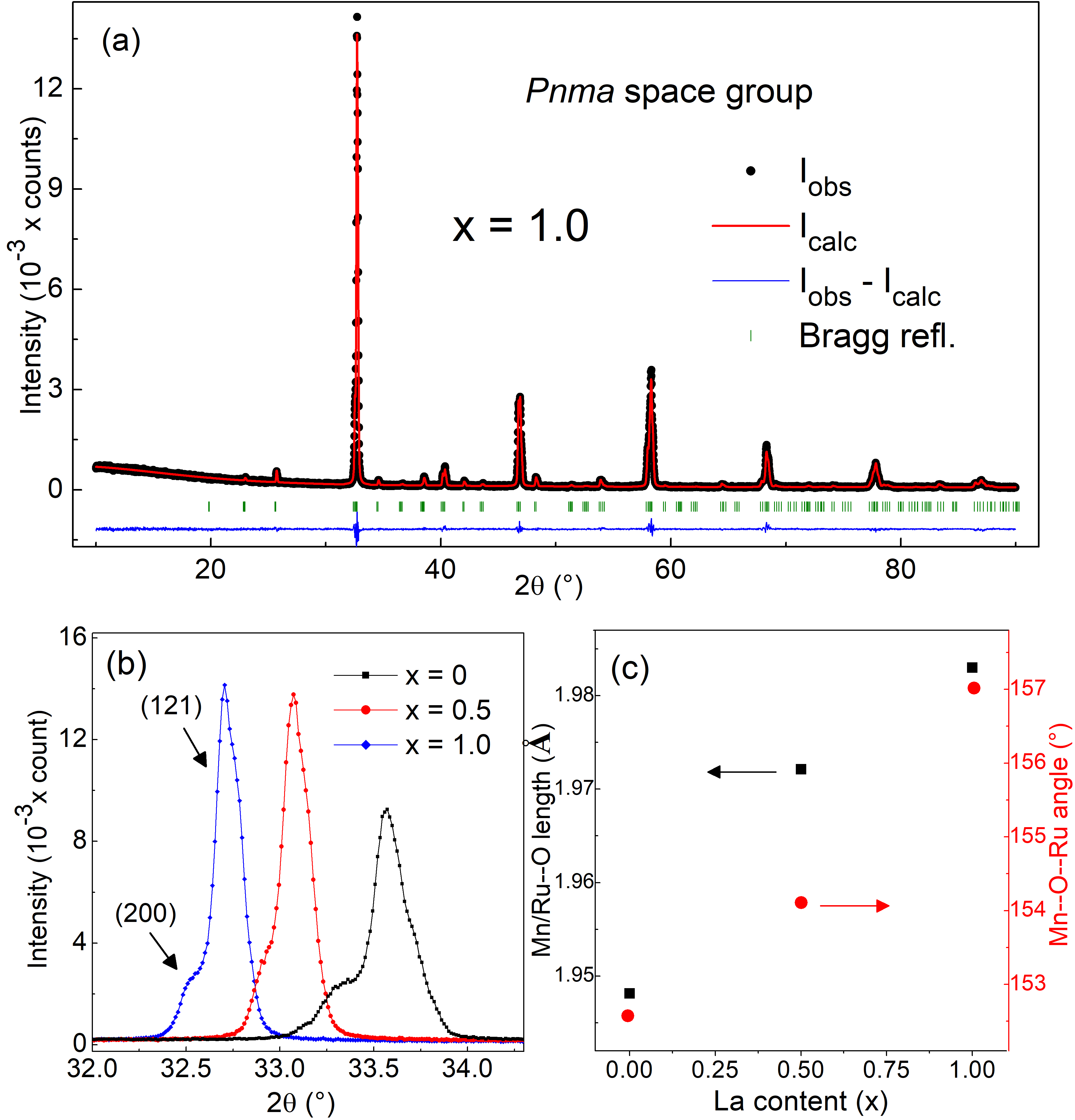}
\end{center}
\caption{(a) Rietveld refinement fitting of room temperature XRD for the $x$ = 1.0 concentration of Ca$_{2-x}$La$_x$MnRuO$_6$. The vertical lines represent the Bragg reflections for the $Pnma$ space group. (b) Magnified view of the (200) and (121) reflections for all investigated samples. (c) Average Mn/Ru--O bond lengths and Mn--O--Ru bond angles as a function of $x$ in Ca$_{2-x}$La$_x$MnRuO$_6$.}
\label{Fig_XRD}
\end{figure}

The XRD patterns confirmed the formation of single-phase perovskites for the all compounds investigated. Fig. \ref{Fig_XRD}(a) shows the Rietveld refinement fitting for $x$ = 1.0 as representative of all the investigated samples, for which the same overall features are observed. The XRD patterns of all compositions could be well fitted using the orthorhombic $Pnma$ space group, in agreement with previous studies of similar MnRu-based perovskites \cite{Granado,Ricciardo,King}. For this space group, Mn and Ru share the same crystallographic site, meaning that the TM ions are disordered throughout the lattice. 

We should mention that preliminary results from an ongoing combined neutron powder diffraction (NPD) and synchrotron X-ray powder diffraction (SXPD) investigation of the $x$ = 0.5 sample confirm the disordered arrangement of Mn and Ru ions along the lattice within the $Pnma$ space group. The results also indicate a deviation of the Mn/Ru ratio from the nominal composition, similar to that reported in a previous work for $x$ = 1.0 \cite{Granado}, possibly associated with the volatility of Ru oxides during sample preparation. Attempts to refine the Mn/Ru and La/Ca concentrations using our conventional XRD data reveal a strong correlation between these fitting parameters, preventing a definitive assessment of this issue in the present work. Nevertheless, given that the same synthesis procedure was used for all compositions, it is reasonable to assume that the evolution of the physical properties described below is not primarily associated with variations in the Mn/Ru ratio across the series.

Fig. \ref{Fig_XRD}(b) depicts magnified views of the (200) and (121) Bragg reflections, highlighting a systematic shift of the peaks toward lower angles with increasing La concentration. This shift is related to the gradual expansion of the unit cell volume ($V$), as shown in Table \ref{T1}, and was expected since the La$^{3+}$ ionic radius (1.36 \AA) is slightly larger than that of Ca$^{2+}$ (1.34 \AA) in XII coordination \cite{Shannon}. The expansion of $V$ is also manifested in the gradual increase in the Mn/Ru--O bond lengths and Mn--O--Ru bond angles, as depicted in Fig. \ref{Fig_XRD}(c). These results should be interpreted with caution given the uncertainty in the refined oxygen atomic positions arising from the relatively weak scattering of Cu $K_{\alpha}$ X-rays by oxygen. Nevertheless, they are consistent with the larger ionic radius of La$^{3+}$ relative to Ca$^{2+}$. In perovskites, the expansion of $V$ is usually accompanied by an increase in crystallographic symmetry \cite{Serrate,Sami}.

\begin{table}
\centering
\caption{Main results obtained from the XRD and SEM data. The numbers in parenthesis correspond to the standard deviations in the last digits.}
\label{T1}

\setlength{\tabcolsep}{3pt}
\small

\resizebox{\columnwidth}{!}{%
\begin{tabular}{c|ccc}
\hline \hline
Sample: & $x$ = 0 & $x$ = 0.5 & $x$ = 1.0 \\
\hline
$a$ (\AA) & 5.3952(2) & 5.4527(1) & 5.55256(1) \\
$b$ (\AA) & 7.5625(2) & 7.6659(2) & 7.7602(1) \\
$c$ (\AA) & 5.3291(2) & 5.4168(1) & 5.4872(1) \\
$V$ (\AA$^{3}$) & 217.43(1) & 226.42(1) & 235.29(1) \\
$\langle$Mn/Ru-O$\rangle$ (\AA) & 1.9481(1) & 1.9721(1) & 1.9830(1) \\
$\langle$Mn-O-Ru$\rangle$ ($^{\circ}$) & 152.58(1) & 154.11(1) & 157.02(1) \\
$R_{wp}$ (\%) & 7.5 & 8.4 & 7.6 \\
$R_{p}$ (\%) & 5.8 & 5.9 & 5.6 \\
\hline
$D$ ($\mu$m) & 6.3$\pm$2.2 & 9.2$\pm$1.9 & 2.3$\pm$0.5 \\
\hline \hline
\end{tabular}%
}
\end{table}

\begin{figure}
\begin{center}
\includegraphics[width=0.48 \textwidth]{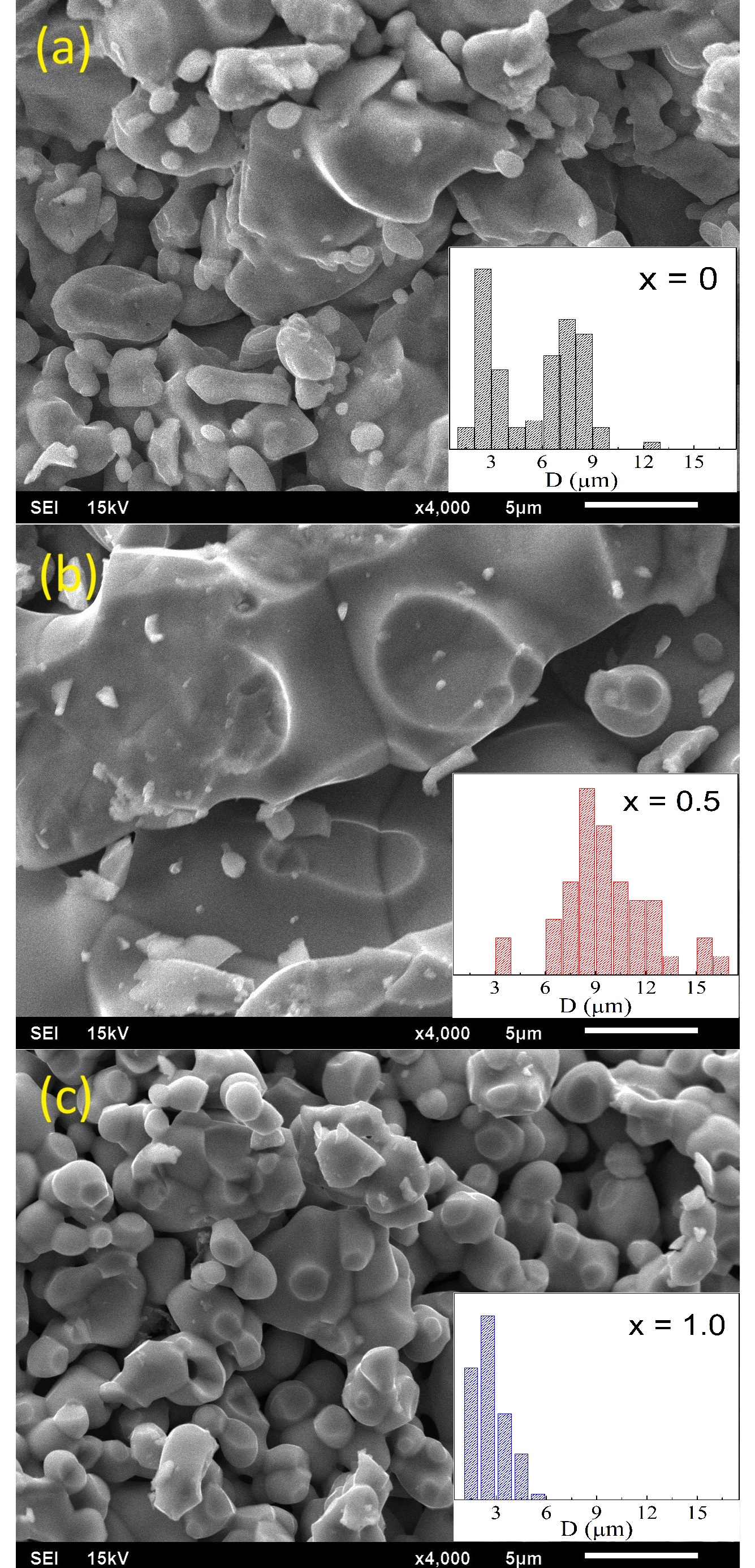}
\end{center}
\caption{SEM images at 4000$\times$ magnification of (a) $x$ = 0, (b) $x$ = 0.5 and (c) $x$ = 1.0 powders. The insets show the respective distribution of grain sizes.}
\label{Fig_mic}
\end{figure}

Fig. \ref{Fig_mic} depicts SEM images of the three samples. Overall, the images show grains characteristic of polycrystalline materials, with grain sizes (GS) on the order of micrometers and well-defined intergrain regions. The GS distribution for $x$ = 0, depicted in the inset of Fig. \ref{Fig_mic}(a), shows a bimodal behavior, with a broad distribution of grains centered around $\sim$3 $\mu$m and $\sim$8 $\mu$m, resulting in an average GS $D$ $\simeq$ 6.3 $\mu$m. For $x$ = 0.5, an increase in GS to $D$ $\simeq$ 9.2 $\mu$m is observed, together with more well-defined grain shapes and a corresponding reduction in the intergrain regions. Conversely, $x$ = 1.0 shows a pronounced decrease in GS, with $D$ $\simeq$ 2.3 $\mu$m, while the grains exhibit substantial coalescence and enhanced intergrain regions. Since grain boundaries are known to be highly defective, usually exhibiting ion vacancies, significant crystalline disorder, and spin frustration, the morphological changes observed across the series are expected to affect the system's magnetotransport properties.

\begin{figure}
\begin{center}
\includegraphics[width=0.48 \textwidth]{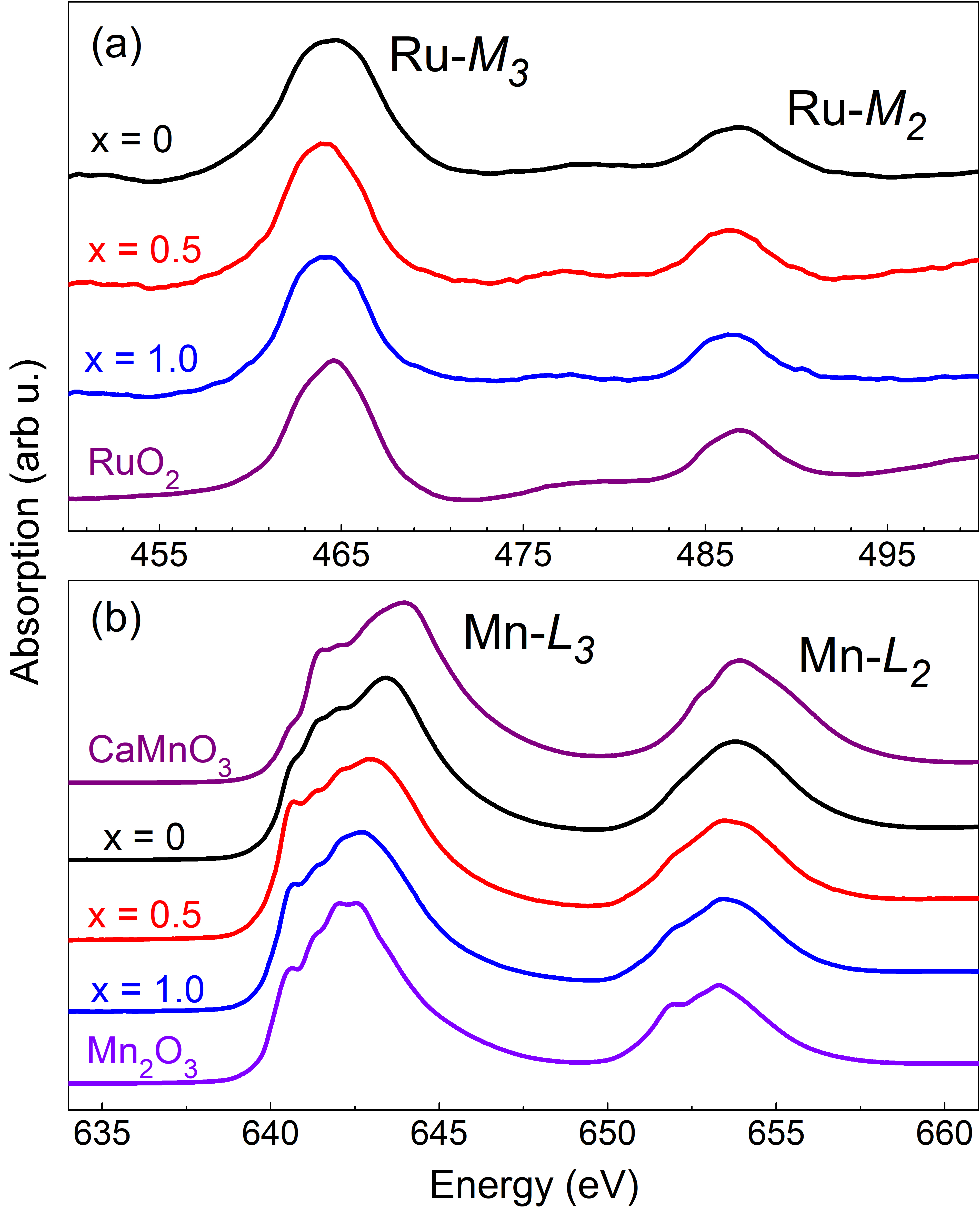}
\end{center}
\caption{Normalized room-temperature XAS spectra for the $x$ = 0, 0.5 and 1.0 samples at the (a) Ru-$M_{2,3}$-edges and (b) Mn-$L_{2,3}$-edges. The spectra of RuO$_2$ is included as a reference for Ru$^{4+}$ configuration, while those of Mn$_2$O$_3$ and CaMnO$_3$ are the references for Mn$^{3+}$ and Mn$^{4+}$, respectively.}
\label{Fig_XAS}
\end{figure}

To investigate the evolution of the Mn and Ru oxidation states upon La substitution, XAS measurements were performed at the Mn $L_{2,3}$ and Ru $M_{2,3}$ edges. Fig. \ref{Fig_XAS}(a) shows the room-temperature Ru $M_{2,3}$-edge XAS data for the series, with the spectrum of RuO$_2$ included as a reference for the Ru$^{4+}$ state. The $M_{2}$ and $M_{3}$ peaks are associated with transitions from the 3$p_{3/2}$ and 3$p_{1/2}$ core levels, respectively, into the Ru 4$d$ band. Overall, a high degree of similarity is observed between the spectrum of RuO$_2$ and those of the samples, suggesting that Ru remains nearly tetravalent across the series. However, the broad line shapes resulting from the relatively short core-hole lifetime of the 3$p$ level, together with the more extended character of the Ru 4$d$ orbitals \cite{Terai}, prevents a precise determination of the individual Ru valences. Therefore, the presence of small amounts of Ru$^{3+}$ and/or Ru$^{5+}$ cannot be ruled out.

Fig. \ref{Fig_XAS}(b) shows the Mn $L_{2,3}$-edge XAS spectra of the three samples, corresponding to 2$p^{6}$3$d^{n}$ $\rightarrow$ 2$p^{5}$3$d^{n+1}$ transitions, together with those of Mn$_2$O$_3$ and CaMnO$_3$ as references for Mn$^{3+}$ and Mn$^{4+}$, respectively. In contrast to the Ru $M_{2,3}$-edge data, significant differences are observed among the spectral features. The line shape of $x$ = 0 is more similar to that of CaMnO$_3$, indicating a predominance of Mn$^{4+}$ in this compound. On the other hand, the spectrum of $x$ = 1.0 is similar to that of Mn$_2$O$_3$ (Mn$^{3+}$). Furthermore, the ``center of mass'' of the $L_2$ and $L_3$ edges systematically shifts toward lower energy as the La$^{3+}$ content increases, indicating that electron doping increases the electronic density at the Mn ions. This evolution across the series is expected to ensure charge neutrality in each sample. An increase in the La$^{3+}$ concentration must therefore be accompanied by a decrease in the overall oxidation states of the TM ions. Given that Ru is observed to remain nearly the same across the series, the Mn valence state must decrease with increasing the La content.

\begin{figure*}
\begin{center}
\includegraphics[width= \textwidth]{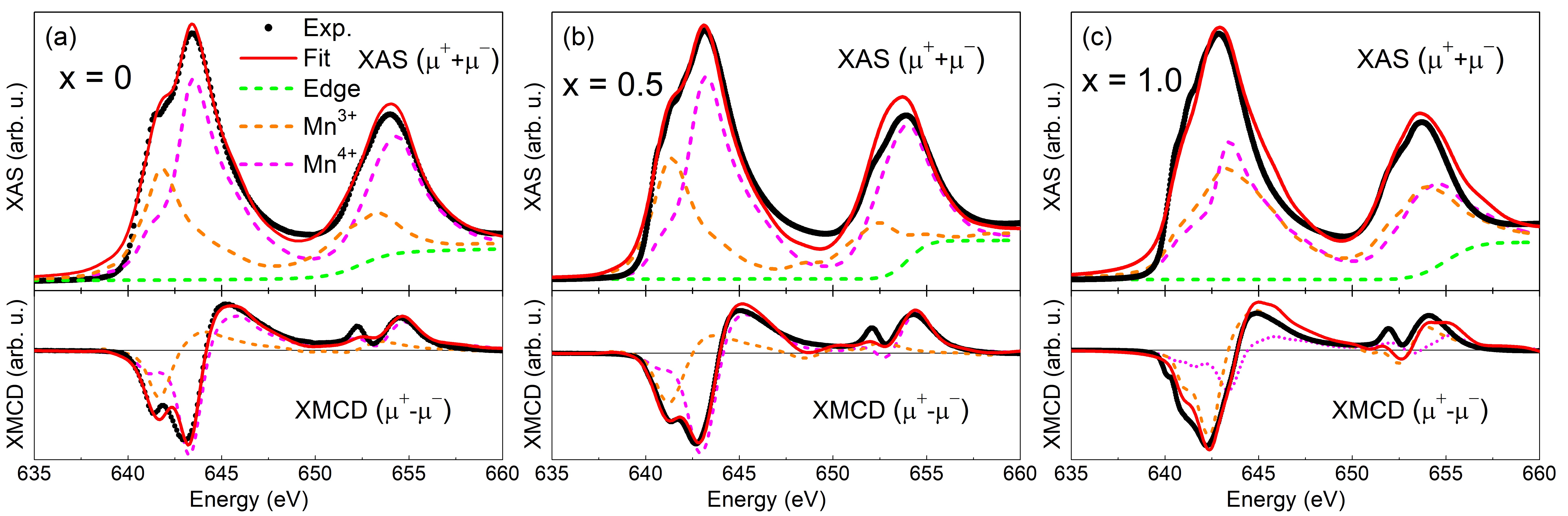}
\end{center}
\caption{Mn-$L_{2,3}$ spectra for (a) $x$ = 0, (b) $x$ = 0.5, and (c) $x$ = 1.0, measured using circularly polarized x-rays at 2 K. The photon spin was aligned parallel ($\mu^{+}$) or antiparallel ($\mu^{-}$) to the 6 T magnetic field. The XAS ($\mu^{+}$+$\mu^{-}$) spectra are shown in the upper panels, while the lower panels display the corresponding XMCD ($\mu^{+}$-$\mu^{-}$) signals. The black solid circles represent the experimental data. The solid red line in (a) corresponds to the best-fit CTMC solution for $x$ = 0, whereas those in (b) and (c) represent the estimated spectra for $x$ = 0.5 and 1.0, respectively. The orange and pink dashed lines represent the individual theoretical contributions from  Mn$^{3+}$ and Mn$^{4+}$, respectively, while the green dashed lines represent the $L_3$ and $L_2$ jump functions.}
\label{Fig_XMCD1}
\end{figure*}

In order to gain insight into the magnetic structure of each compound, we carried out XMCD measurements at the Mn $L_{2,3}$ and Ru $M_{2,3}$ edges. The resulting Mn $L_{2,3}$-edge dichroic signals are shown in Fig. \ref{Fig_XMCD1}. These are similar to those reported in previous XMCD studies of Mn in octahedral symmetry, in which the $L_{3}$ and $L_{2}$ signals exhibit opposite signs \cite{Terai,Burnus,Coutrim,Koide,Kuepper}. More specifically, previous studies have reported two well-separated XMCD peaks at the $L_{3}$ edge for Mn$^{4+}$ \cite{Burnus,Coutrim}. In contrast, for Mn$^{3+}$, these two peaks are largely convoluted, typically resulting in a nearly single $L_{3}$-edge signal with a subtle shoulder on the low-energy side \cite{Koide}. As shown in Fig. \ref{Fig_XMCD1}, we observe two well-separated $L_{3}$ signals for $x$ = 0 and a nearly single signal for $x$ = 1.0, while the line shape for $x$ = 0.5 represents an intermediate scenario between these two extremes \cite{Terai,Koide,Kuepper}. These results confirm the gradual evolution from Mn$^{4+}$ to Mn$^{3+}$ with increasing La doping. This trend is also reproduced by our charge-transfer multiplet calculations (CTMC), as discussed below.

The solid red line in Fig. \ref{Fig_XMCD1}(a) represents the best-fit solution to the XMCD spectrum for $x$ = 0 within the CTMC, obtained after testing several models and scenarios. The fit yields a Mn$^{4+}$ fraction of 64.2\%, indicating a substantial Mn$^{3+}$ fraction even in the pristine compound. This finding further suggests the presence of some Ru$^{5+}$ ions and/or oxygen vacancies in the sample. For $x$ = 0.5 and 1.0, estimates based on the model adopted for $x$ = 0 yield Mn$^{3+}$ fractions of 36.0\% and 53.0\%, respectively. The increase in the Mn$^{3+}$ fraction with increasing $x$ further supports the XAS results.

The orbital ($m_L$) and spin ($m_S$) moments of Mn were calculated from the expectation values of $\langle L_z \rangle$ and $\langle S_z \rangle$ using the CTMC. As Table \ref{Tmag} shows, the $m_L$ are negligibly small, as expected for Mn$^{3+}$/Mn$^{4+}$. In contrast, the $m_S$ are sizable, and fall within the range of previously reported theoretical values \cite{Burnus,Kuepper}, although they are smaller than those expected for Mn$^{3+}$/Mn$^{4+}$ ions based on an atomistic picture. This reduction may be partly attributed to the delocalized character of some of the valence electrons. The systematic increase in $m_S$ with increasing $x$ is also consistent with the Mn$^{4+}$ $\rightarrow$ Mn$^{3+}$ trend.

\begin{table*}
\centering
\caption{Main results obtained from the multiplet calculations for Mn $L_{2,3}$-edge, $M(T)$ and $M(H)$ data.}
\label{Tmag}

\footnotesize
\setlength{\tabcolsep}{3pt}
\renewcommand{\arraystretch}{1.2}

\begin{tabular*}{\textwidth}{@{\extracolsep{\fill}}c|ccc|cccc|ccc@{}}
\hline\hline

Sample
& \makecell{Mn$^{4+}$\\frac. (\%)}
& $m_s$ ($\mu_B$)
& $m_l$ ($\mu_B$)
& $T_C$ (K)
& \makecell{$\theta_{CW}$\\(K)}
& \makecell{$\mu_{eff}$\\($\mu_B$/f.u.)}
& \makecell{$\mu_{calc}$\\($\mu_B$/f.u.)}
& \makecell{$M$(5 T)\\($\mu_B$/f.u.)}
& \makecell{$M_R$\\($\mu_B$/f.u.)}
& $H_C$ (T) \\

\hline

$x$ = 0   & 64.2 & 1.515 & -0.042 & 206 & +216 & 4.3 & 4.6 & 2.1 & 0.7 & 0.04 \\

$x$ = 0.5 & 64.0 & 1.821 & -0.043 & 291 & +291 & 4.8 & 5.1 & 2.8 & 1.3 & 0.11 \\

$x$ = 1.0 & 47.0 & 2.115 & -0.039 & 192 & +205 & 5.7 & 5.6 & 3.0 & 1.5 & 0.24 \\

\hline\hline

\end{tabular*}
\end{table*}

For the CTMC, $O_h$ symmetry was assumed for Mn$^{4+}$, whereas a tetragonal distortion ($D_{4h}$ symmetry) was allowed for the Jahn-Teller-active Mn$^{3+}$ ions.  The corresponding ground-state configurations for $x$ = 0 can be found in SM. For Mn$^{4+}$, the dominant charge-transfer contribution involves ligand holes of eg symmetry, resulting in a finite occupation (0.42 electrons) of the nominally empty $e_g$ shell. Similarly, the Mn$^{3+}$ ground state is dominated by the ionic $e_{g}^{2}b_{2g}^{1}a_{1g}^{1}$ configuration, followed by charge-transfer configurations predominantly involving ligand holes of $b_{1g}$ and $a_{1g}$ symmetry, with a preferential contribution from the former. Accounting for the relative Mn$^{3+}$ and Mn$^{3+}$ populations for $x$ = 0 yields an average ligand-hole occupation of approximately 0.49 per Mn site, of which 79\% is associated with orbitals of octahedral $e_g$ symmetry. This predominantly $\sigma$-type Mn--O hybridization suggests that the Mn $d_{x^{2}-y^{2}}$ and $d_{z^2}$ orbitals may play an important role in the magnetotransport properties of the system.

In principle, the individual magnetic moments of the TM ions can also be estimated using the XMCD sum rules \cite{Thole,Carra}. However, their applicability at the Mn $L_{2,3}$ edges has been questioned owing to the strong overlap between the $L_{2}$ and $L_{3}$ spectral contributions \cite{Groot2,Goering}. Furthermore, charge-transfer effects can lead to a redistribution of spectral weight between the two edges, complicating the application of the sum rules, particularly the spin sum rule, an issue that warrants further investigation. Nevertheless, using parameters derived from the CTMC, the sum-rule analysis also suggests an increase in $m_S$ with La doping. Further details of the CTMC and sum-rule calculations are provided in the SM.

\begin{figure}
\begin{center}
\includegraphics[width=0.49 \textwidth]{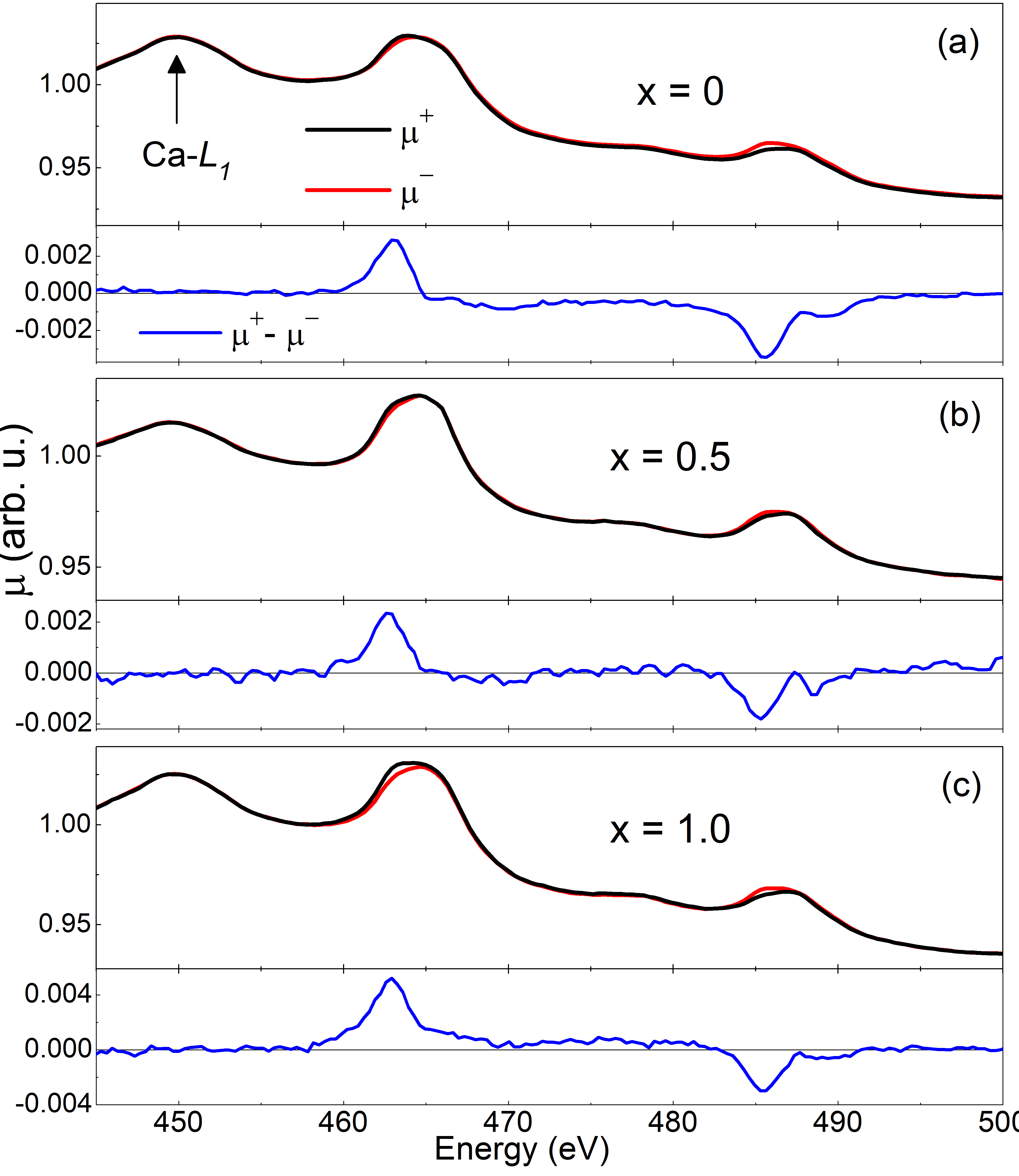}
\end{center}
\caption{Ru-$M_{2,3}$ spectra of (a) $x$ = 0, (b) $x$ = 0.5 and (c) $x$ = 1.0, taken with circularly polarized x rays at 2 K. The broad peaks at $\sim$450 eV correspond to Ca-$L_{1}$ absorption. The photon spin was aligned parallel ($\mu^{+}$, black) and antiparallel ($\mu^{-}$, red) to the 6 T magnetic field, and the difference spectra are shown in blue.}
\label{Fig_XMCD2}
\end{figure}

Fig. \ref{Fig_XMCD2} displays the Ru $M_{2,3}$-edge XMCD spectra for $x$ = 0, 0.5, and 1.0, measured under the same conditions ($H$ = 6 T and $T$ = 2 K). For all compounds, the dichroic signals have opposite signs to those measured at the Mn $M_{2,3}$ edges, indicating AFM coupling between Mn and Ru, which gives rise to FIM behavior. The weak intensity of the Ru $M_{2,3}$-edge XMCD signals precludes the application of the sum rules, while a quantitative interpretation of these spectra based on CTMC lies beyond the scope of the present study. These weak signals may be related to SOC effects \cite{Harano,Kim} and/or competing AFM Ru--Mn and FM Ru--Ru interactions in these disordered materials, as suggested by our DFT results. The delocalized character of the Ru electrons at the Fermi level may also contribute to this behavior. In this context, it is interesting to note that the XMCD signal intensity for $x$ = 0 and 0.5 is nearly half that observed for $x$ = 1.0. As indicated by our XAS results, this difference cannot be attributed to substantial changes in the Ru oxidation state. Instead, it is most likely associated with greater electron delocalization in the $x$ = 0 and 0.5 compounds, resulting from enhanced TM--O orbital hybridization, as suggested by our XRD and electrical transport data. This interpretation will be further discussed in the context of the magnetotransport properties.

\begin{figure}
\begin{center}
\includegraphics[width=0.49 \textwidth]{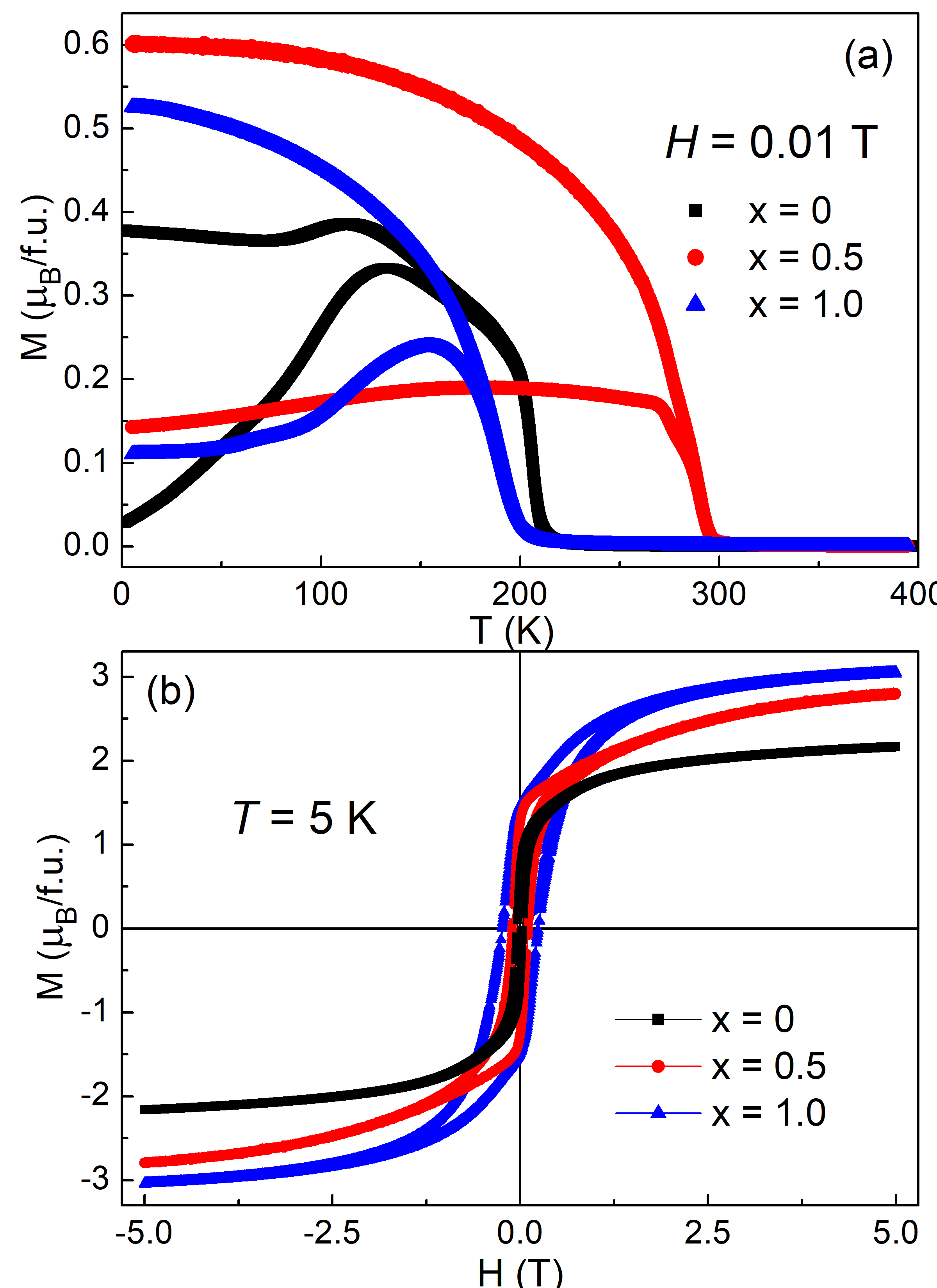}
\end{center}
\caption{(a) ZFC-FC $M(T)$ curves measured on Ca$_{2-x}$La$_x$MnRuO$_6$ with H = 0.01
T. (b) $M(H)$ curves measured at 5 K.}
\label{Fig_PPMS}
\end{figure}

Fig. \ref{Fig_PPMS}(a) shows the ZFC-FC $M(T)$ data. Qualitatively, the curves exhibit FM/FIM-like features. However, the magnitude of the magnetization at low temperatures is much smaller than expected for FM coupling between Ru and Mn, and is most likely associated with FIM behavior resulting from AFM coupling between the TM ions, as suggested by the XMCD results. The $M(T)$ curves of the $x$ = 0 sample are fairly similar to those previously reported for this compound, with a first magnetic transition at $T_C$ $\simeq$ 206 K associated with the Mn--Ru AFM coupling \cite{Ricciardo}. Interestingly, a second anomaly is clearly observed at lower temperatures ($\sim$113 K), which is most likely related to the nearest-neighbor Mn-Mn interaction induced by ASD. In this context, it is important to note that the CaMnO$_3$ perovskite exhibits G-type AFM ordering of its Mn$^{4+}$ ions around this temperature \cite{Trokiner}.

The $x$ = 0.5 sample presents magnetic ordering at $T_C$ $\simeq$ 291 K, meaning that the electron doping achieved by 25\% substitution of Ca by La leads to a remarkable increase in $T_C$ of about 170 K/$e$ with respect to the pristine $x$ = 0 compound. Such an increase is larger than those reported for the prototypical HM DPs Sr$_2$FeMoO$_6$ and Sr$_2$FeReO$_6$, for which the increase in $T_C$ achieved by partial La$^{3+}$ for Sr$^{2+}$ substitution is about 70 and 140 K/$e$, respectively \cite{Navarro,Blasco}. Interestingly, for $x$ = 1.0, a $T_C$ $\simeq$ 191 K is observed, meaning that additional electron doping does not further increase $T_C$. On the contrary, a decrease of -198 K/$e$ occurs for $x$ = 1.0 with respect to $x$ = 0.5. Usually, the electron-doping-induced increase of $T_C$ in HM DPs is ascribed to the enhancement of band filling at the Fermi level, as well as to the strengthening of the orbital hybridization between the TM ions \cite{Serrate}. Therefore, the changes in $T_C$ are intimately related to variations in the crystallographic and electronic structures. In the case of the $x$ = 1.0 concentration in the Ca$_{2-x}$La$_x$MnRuO$_6$ system, our XRD data demonstrated a longer Mn/Ru--O bond length and, as our DFT results will show, an energy gap opens at the Fermi level for this compound. We shall return to this subject shortly.

The Curie-Weiss temperatures ($\theta_{CW}$) were extracted by fitting the susceptibility data in the paramagnetic regime to the Curie-Weiss (CW) law. The resulting values, displayed in Table \ref{Tmag}, are fairly close to $T_C$ for all compounds. However, their positive signs suggest a predominance of FM interactions, in apparent unconformity with the XMCD results and the overall features of the $M(T)$ curves. A positive $\theta_{CW}$ is often observed in FIM DPs. Within molecular field theory, $\theta_{CW}$ reflects a weighted sum over all exchange interactions across the lattice. Consequently, in a two-sublattice system, FM intra-sublattice interactions can dominate over AFM inter-sublattice couplings at high temperatures, even though antiparallel spin ordering locks in below $T_C$. In this context, the ASD-induced short-range FM Mn--Mn and Ru--Ru interactions likely contribute to the positive sign of $\theta_{CW}$, as will be discussed in the context of DFT results.

Other ingredients may also account for the apparent discrepancy between the positive $\theta_{CW}$ and the AFM coupling revealed by XMCD. Here, we anticipate the delocalized character of some valence electrons in this system, which violates the localized-moment assumption inherent to the Curie-Weiss model \cite{Ashcroft}. For instance, as previously mentioned, the prototypical HM DP Sr$_2$FeMoO$_6$ exhibits a positive $\theta_{CW}$ \cite{Martinez}, from which FM coupling between Fe and Mo might naively be inferred. Nevertheless, the Fe$^{3+}$ and Mo$^{5+}$ moments align antiparallel below $T_C$ to yield a FIM ground state, as confirmed by NPD and XMCD measurements \cite{Besse,Sanchez,Kapusta}. This apparent contradiction arises from an effective double-exchange-like mechanism mediated by itinerant Fe/Mo $t_{2g}$ electrons, which imparts a strong FM correlation energy across the lattice and drives $\theta_{CW}$  to a large positive value. Similar behavior is observed for other HMs, such as FeRe-, FeOs- and CrRu-based DPs, where double-exchange-like orbital hybridization generates strong FM correlations that dominate the high-temperature magnetic susceptibility \cite{Liu,Kang,Zhao,Rodgers}.

From the CW fit, we also obtain the effective magnetic moments, yielding $\mu_{eff}$ = 4.3, 4.8 and 5.7 $\mu_B$/f.u. for $x$ =0, 0.5 and 1.0, respectively. The gradual increase of $\mu_{eff}$ provides further evidence for the decrease in the Mn valence state with La-doping inferred from the XAS analysis, whereas a reduction of the Ru valence would be expected to have the opposite effect within the spin-only approximation. The observed $\mu_{eff}$ can be compared with the expected moments calculated using the equation often employed for systems containing two or more magnetic ions \cite{PRB2020}
\begin{equation}
\mu= \sqrt{{\mu_1}^2 + {\mu_2}^2 + {\mu_3}^2 +...} . \label{EqMu}
\end{equation}
Assuming the Mn$^{3+}$/Mn$^{4+}$ and Ru$^{4+}$/Ru$^{5+}$ ratios obtained from the multiplet calculations, and adopting the spin-only approximation for the individual magnetic moments of Mn$^{3+}$ (4.9 $\mu_B$), Mn$^{4+}$ (3.9 $\mu_B$), Ru$^{4+}$ (2.8 $\mu_B$), and Ru$^{5+}$ (3.9 $\mu_B$) \cite{Ashcroft}, the calculated effective magnetic moments ($\mu_{calc}$) are 5.3, 5.4, and 5.6 $\mu_B$/f.u. for $x$ = 0, 0.5, and 1.0, respectively. Although quantitative discrepancies are apparent, particularly at lower La concentrations, these estimates neglect the effects of metal-ligand covalency, spin-orbit coupling, and possible residual magnetic correlations in the paramagnetic regime. Nevertheless, the calculated evolution of $\mu$ is consistent with the experimental trend and supports the progressive reduction of Mn oxidation state upon La substitution.

The $M(H)$ loops measured at 5 K, depicted in Fig. \ref{Fig_PPMS}(b), also show FM/FIM-like features for all samples. Again, the magnitude of the magnetization at $H$ = 5 T [$M(5 T)$] is significantly smaller than expected for FM coupling between Ru$^{4+}$/Ru$^{5+}$ (respectively 4$d^4$, S = 2/2 and 4$d^3$, S = 3/2) and Mn$^{3+}$/Mn$^{4+}$ (respectively 3$d^4$, S = 4/2 and 3$d^3$, S = 3/2), pointing to a scenario of FIM behavior resulting from AFM coupling. However, the overall $M(5 T)$ values observed are larger than those obtained by subtracting the Ru moment from the Mn moment within the simple collinear FIM picture. This further suggests additional contributions to the magnetization arising from the Mn-Mn and Ru-Ru interactions induced by ASD. In any case, the gradual increase of $M(5 T)$ with $x$ is consistent with the Mn$^{4+}$ $\rightarrow$ Mn$^{3+}$ trend. It is interesting to note that the coercive field, $H_C$, also increases systematically with La-doping. This may affect the system's magnetotransport properties, since $H_C$ may be related to domain walls, which, in turn, are usually associated with the defective and frustrated character of the grain boundaries, representing a barrier to electron transport.

\begin{figure*}
\begin{center}
\includegraphics[width= \textwidth]{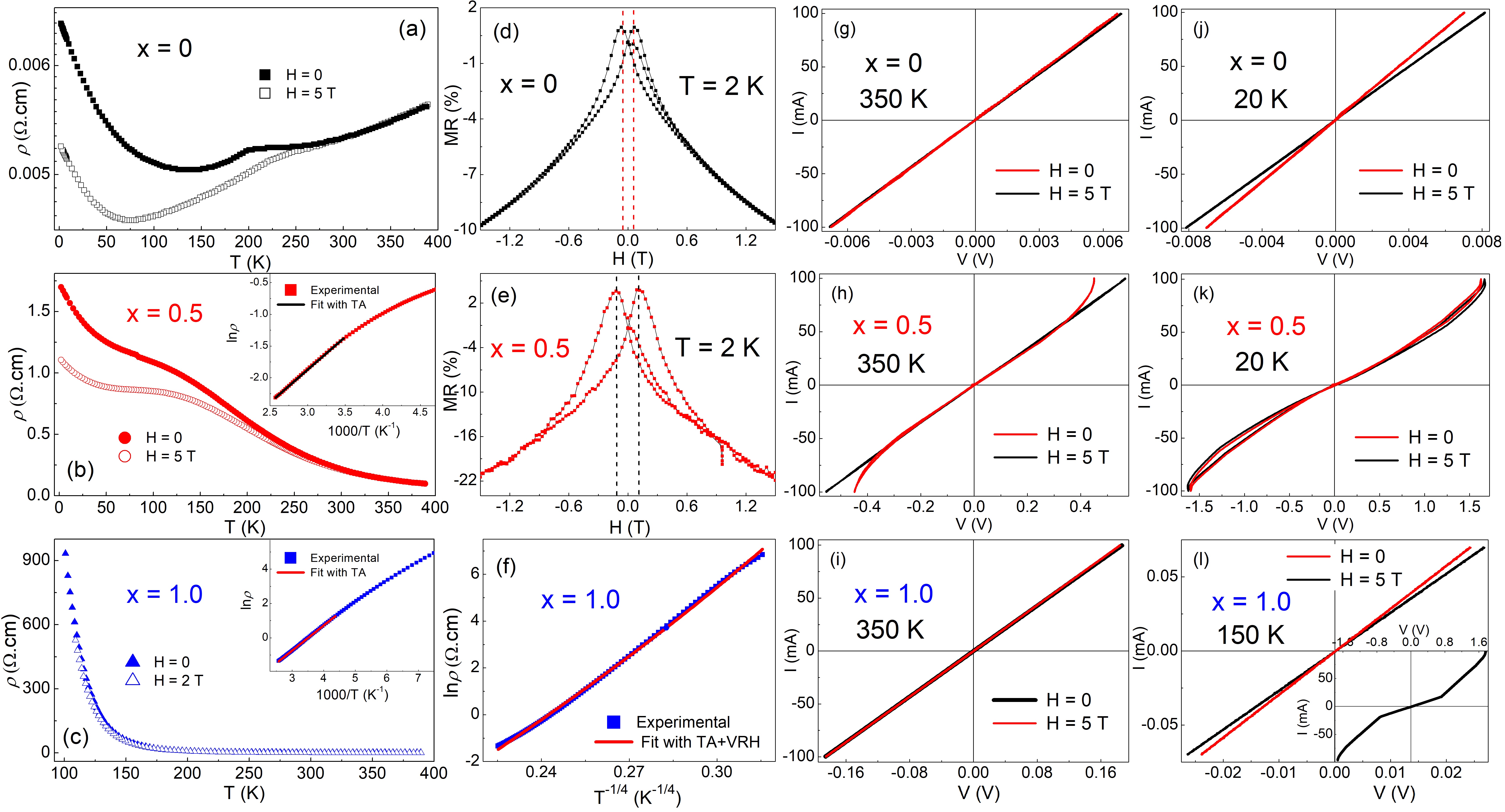}
\end{center}
\caption{$\rho(T)$ and MR measured for $H$ = 0 and 5 T for (a) $x$ = 0, (b) $x$ = 0.5 and (c) $x$ = 1.0. The insets show the fit of high temperature with TA molde. (d) and (e) show \textit{butterfly} loops for $x$ = 0 and 0.5, where the vertical lines correspond to the $H_C$ obtained from the $M(H)$ data.(f) Fit of $\rho(T)$ for $x$ = 1.0 with combined TA and VRH models. (g)-(i) show $I-V$ curves for the all the samples at 350 K, measured with $H$ =0 and 5 T. (j)-(k) show $I-V$ for $x$ = 0 and 0.5 at 20 K. (l) $I-V$ curves for $x$ = 1.0 at 150 K for a low $V$ interval, where the inset shows the $H$ = 0 curve for a wide interval.} 
\label{Fig_rho}
\end{figure*}

The electrical resistivity as a function of temperature [$\rho(T)$] curves were acquired at $H$ = 0 and 5 T, as depicted in Figs. \ref{Fig_rho}(a)-(c). For $x$ = 0, the curves exhibit metallic-like behavior at high temperatures. Around $T_C$, $\rho$ decreases noticeably, and the $H$ = 0 and $H$ = 5 T curves begin to bifurcate. This demonstrates a strong correlation between the magnetic and transport properties in this compound. As the temperature decreases further, a change in the slope of the curves is observed. The insulating-like behavior of the curves at lower temperatures, together with the remarkable magnetoresistance (MR) below $T_C$, is typical of HM perovskites exhibiting intergrain tunneling MR, in which the defective nature of the grain surfaces leads to insulating behavior even when the grain cores are metallic, with spin-dependent scattering becoming relevant at temperatures well below $T_C$ due to the highly frustrated character of the grain boundaries \cite{Serrate,Ritter}.

Qualitatively, the $\rho(T)$ curves of $x$ = 0.5 exhibit semiconducting-like behavior, as shown in Fig. \ref{Fig_rho}(b). However, the quantitative increase in $\rho$ with decreasing temperature is much smaller than the logarithmic behavior usually observed in semiconductors/insulators. Furthermore, the $H$ = 0 and 5 T curves begin to deviate significantly around $T_C$, and a change in their slope is observed at lower temperatures, accompanied by a more pronounced increase in $\rho$. Again, these characteristics are typical of intergrain tunneling MR. Therefore, it is possible that this compound is intrinsically metallic, with its semiconducting-like behavior arising from spin-dependent scattering at the grain boundaries. Attempts to produce a single-crystalline sample are underway to address this issue. In contrast to $x$ = 0 and 0.5, the curves of $x$ = 1.0 show insulating behavior, with a logarithmic increase in $\rho$ with decreasing temperature. The electrical resistance of this sample reached the detection limit of the equipment at $\sim$100 K, preventing the investigation of its transport properties at lower temperatures.

The $MR$, here defined as $MR(H)$ = 100$\times$[$\rho(H)-\rho(0)$]/$\rho(0)$, gradually increases with La-content, reaching $\sim$20\%, 35\% and 42\% at low-temperature for $x$ = 0, 0.5 and 1.0, respectively. We further investigated the low-temperature $MR$ by performing field-cycled $MR(H)$ measurements at 2 K for the samples $x$ = 0 and 0.5. As shown in Figs. \ref{Fig_rho}(d) and (e), both curves exhibit a butterfly-like shape. This provides further evidence that these are HM materials in which intergrain tunnelling effects dominate the $MR$ properties \cite{Tokura,Serrate,Marest}.

For a better understanding of the butterfly-like curves, vertical lines corresponding to the coercive fields extracted from the $M(H)$ curves are included in Figs. \ref{Fig_rho}(d)-(e). Despite the fact that the $M(H)$ loops were measured at 5 K with a maximum applied field of 7 T, the $H_C$ values reasonably coincide with the points where the $MR$ curves change their signal, suggesting a close connection between the coercivities in the $M(H)$ and $MR$ curves. Here, we recall that a material's $H_C$ is often related to domain-wall motion, and in polycrystalline compounds the domains commonly correspond to the grains. These results, together with the concomitant increase of $H_C$ and $MR$ with $x$, demonstrate that the grain boundaries play an important role in the magnetotransport properties of Ca$_{2-x}$La$_x$MnRuO$_6$.

As the insets of Figs. \ref{Fig_rho}(b) and (c) show, the high temperature region of the curves for $x$ = 0.5 and 1.0 can be well fitted using the Arrhenius equation for the thermally activated (TA) model \cite{Ashcroft,Hong}, yielding activation energies ($E_A$) of 87 meV and 131 meV, respectively. The small-polaron hopping (SPH) model \cite{Kumar} provides comparably good fits over the same temperature range, but yields estimated $E_A$ values approximately 30\% higher than those obtained using the TA model. The low-temperature regions of all curves cannot be adequately fitted using any of the three mechanisms considered: TA, SPH, or variable-range hopping (VRH) \cite{Hong,Mott}. This suggests that a more complex mechanism may be responsible for the low-temperature conductivity. However, Fig. \ref{Fig_rho}(f) shows that a broad temperature range for $x$ = 1.0 can be well fitted by combining the TA and VRH models, yielding a reduced $E_A$ of 25 meV. Previous studies argue that such a dual-conduction model may be applicable only to systems with small energy gap and strong localization, in which the activation and hopping energies can both be comparable to the thermal energy over an extended temperature range \cite{Hong}. This appears to be consistent with a relatively stronger localization in the present material. However, an activation energy lower than that estimated for $x$ = 0.5 seems inconsistent with the characteristics of the $\rho(T)$ curves. In this regard, one must consider the possibility that the good fit results merely from the increased number of adjustable parameters.

To further investigate the magnetotransport properties of the system, current (I)-voltage (V) measurements were performed at temperatures above and below $T_C$, with $H$ = 0 and 5 T. As Figs. \ref{Fig_rho}(h) and (k) show, linear response is observed for $x$ = 0 above and below $T_C$, suggesting a robust metallic state characteristic of a wide-bandwidth system \cite{Kumari}. At low temperatures, the slope of the I-V curve increases upon application of $H$, indicating enhanced electrical conductivity. This behavior is likely due to $H$-induced alignment of otherwise frustrated spins at the grain boundaries, consistent with the non-negligible MR observed in the $\rho(T)$ curves.

For $x$ = 0.5, the I-V curve measured at 350 K with $H$ = 0 is also linear. Interestingly, upon application of $H$ = 5 T, the curve becomes nonlinear. Similar behavior has been observed in films of simple perovskite manganites, in which the application of $H$ induces a transition to a metallic state by modulating the metal-insulator transition temperature \cite{Kumari,Singh2}. However, Fig. \ref{Fig_rho}(b) shows that applying $H$ = 5 T does not render the $x$ = 0.5 sample metallic at 350 K. Therefore, this behavior is unlikely to reflect a $H$-induced transition to a fully metallic state. Instead, it may be associated with an intermediate-bandwidth regime in which metallic and insulating regions coexist (\textit{i.e.} grain's core and boundaries), potentially giving rise to nonlinear transport. Nonlinear conduction is also evident in the curves measured at 20 K. In addition, the I-V cycles exhibit a small hysteresis at this temperature. This may arise from Joule heating and/or charge trapping and de-trapping \cite{Kumari,Mercone}. The superlinear characteristics of the curves suggest that the later mechanism is more relevant in this compound, with charges passing through more conductive regions potentially becoming trapped at less conductive regions, such as grain boundaries \cite{Brice}.

For $x$ = 1.0, the I-V curves measured at 350 K are linear, with no evidence of $H$-induced changes, as expected for an insulating material. The I-V curves at 20 K could not be measured for this composition because of instrumental limitations. Nevertheless, interesting behavior is already observed at 150 K. As shown in Fig. \ref{Fig_rho}(l), the curves are linear at low applied voltages. At higher voltages, however, a dielectric breakdown-like process appears to occur, accompanied by a rapid increase in current. Similar behavior has been reported for narrow-bandwidth perovskites \cite{Mercone,Casais}.

Overall, the $\rho(T)$ and I-V data suggest that the Ca$_{2-x}$La$_x$MnRuO$_6$ series evolves from a wide-bandwidth system at $x$ = 0, the composition with the smallest lattice parameters, through an intermediate-bandwidth state at $x$ = 0.5, and finally to a narrow-bandwidth state at $x$ = 1.0, where the unit cell is largest. The opposite trend has been observed in simple perovskite manganites \cite{Kumari,Singh2}. This discrepancy primarily arises because the dominant pathway for electrical conduction in manganites involves $e_g$-$e_g$ orbital-hybridization, whose overlap decreases as the bond angle deviates from 180$^{\circ}$. In contrast, as discussed below, the most relevant hybridization pathway in our system involves Mn $e_g$-Ru $t_{2g}$ orbitals, whose hybridization is expected to strengthen as the Mn-O-Ru bond angle decreases. Changes in the Mn/Ru-O bond lengths may also contribute to the evolution of the magnetotransport properties across the series. We return to this subject in Section IV.

\begin{figure*}
\begin{center}
\includegraphics[width= \textwidth]{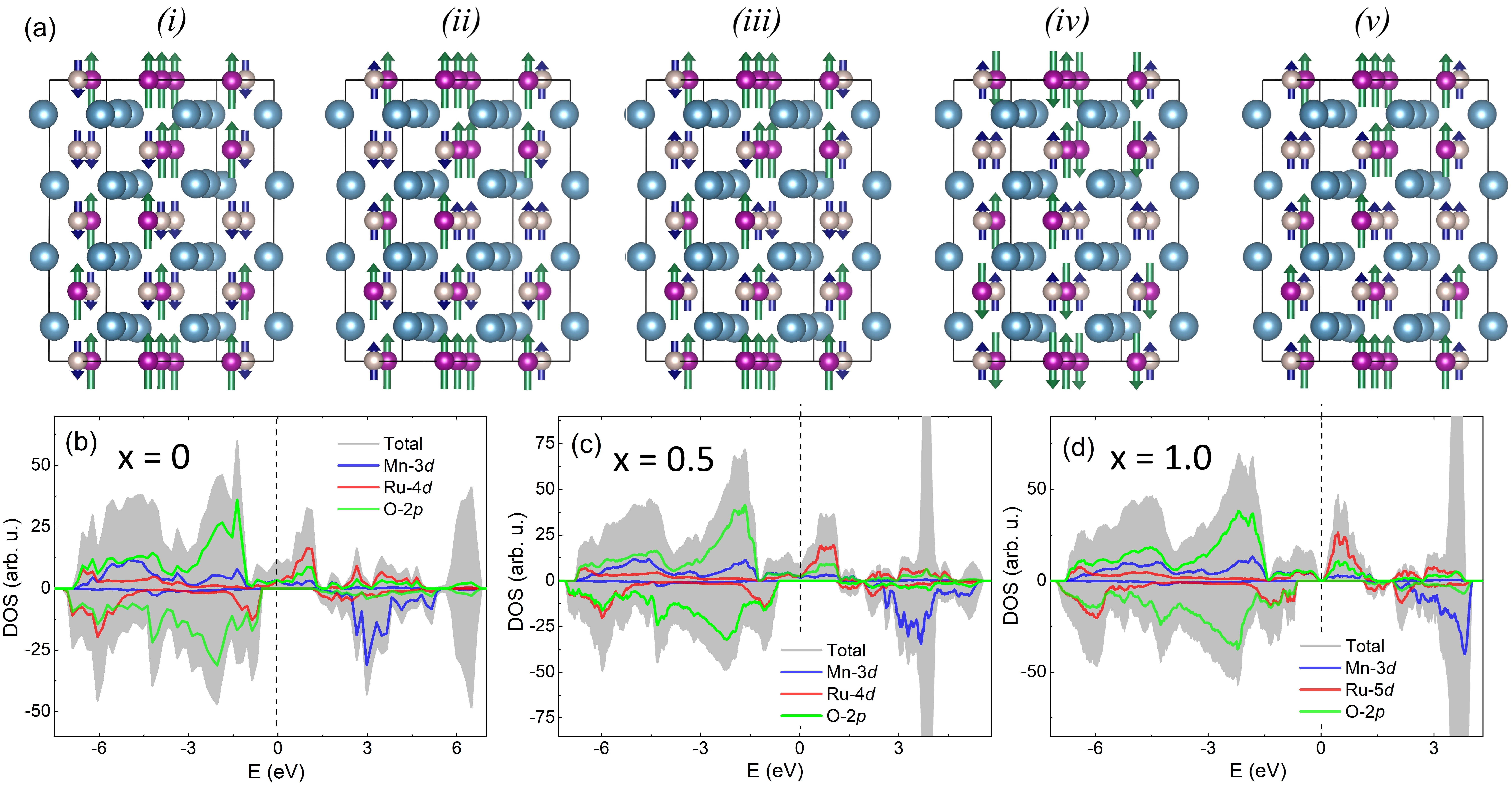}
\end{center}
\caption{(a) Schematic view of the spin arrangements for the five conformations considered in the DFT calculations resumed in Table \ref{T3}. (b)-(d) shows the Total, Mn-3$d$, Ru-4$d$ and O-2$p$ DOS for $x$ = 0, 0.5 and 1.0, respectively, within the the most energetically stable magnetic configuration, conformation i.}
\label{Fig_DFT}
\end{figure*}

The DFT calculations were carried out using 8-f.u. SQS structures created for each compound in order to mimic the random distribution of Mn and Ru ions throughout the lattice. To better understand the coupling between the magnetic moments of the Mn and Ru ions in the presence of disorder, we investigated the energetic stability of five different conformations for each compound, in which the initial coupling between the TM ions can be AFM or FM, as depicted in Fig. \ref{Fig_DFT}(a). Table \ref{T3} shows the resulting energy ($E$) and magnetization ($M$) per f.u. for the considered magnetic configurations, in which the magnetic character of each nearest-neighbor pair was classified according to the relative orientation of the converged local magnetic moments. A pair was denoted as FM when the two local moments were parallel ($m_{i}m_j>$ 0) and as AFM when they were antiparallel ($m_{i}m_j<$ 0). For a given pair type (Mn--Mn, Ru--Ru, or Mn--Ru), the designation FM or AFM was used when all nearest-neighbor pairs exhibited the same alignment. When both alignments were present, the terms predominantly FM and predominantly AFM indicate $N_{FM}>N_{AFM}$ and $N_{AFM}>N_{FM}$, respectively, whereas mixed denotes $N_{FM}$ = $N_{AFM}$. These labels refer exclusively to the relative orientation of the calculated local magnetic moments and should not be interpreted as a direct determination of the sign of the exchange coupling $J_{ij}$.

As Figs. \ref{Fig_DFT}(a)-(c) show, for the three compounds investigated here, the occupied density of states (DOS) for Mn-3$d$ orbitals is dominated by spin-up states, while the Ru-4$d$ orbitals are populated predominantly by down-spin states. This corroborates the scenario in which the Mn-Ru coupling is AFM, resulting in the FIM behavior observed experimentally. Also importantly, the most energetically favorable conformation is the one in which both the Mn--Mn and Ru--Ru nearest-neighbor couplings are FM. As will be discussed in the next section, this has important implications for the magnetotransport properties of the system.

\begin{table*}
\centering
\caption{Energy ($E$) and magnetic moment ($M$) per formula unit for distinct magnetic conformations in SQS-disordered Ca$_{2-x}$La$_x$MnRuO$_6$ structures, where ``Pred.'' means the predominant magnetic conformation.}
\label{T3}

\setlength{\tabcolsep}{12pt}

\begin{tabular}{c|ccc|c|c|c}
\hline\hline

Conform. &
\multicolumn{3}{c|}{Magnetic interactions} &
\multicolumn{3}{c}{$E$ (eV/f.u.)/$M$ ($\mu_B$/f.u.)} \\

\hline

& Mn--Ru: & Mn--Mn: & Ru--Ru:
& $x=0$:
& $x=0.5$:
& $x=1.0$: \\

$(i)$ & AFM & FM & FM
& \phantom{+}0.000/1.10
& \phantom{+}0.000/1.50
& \phantom{+}0.000/2.00 \\

$(ii)$ & Pred. AFM & FM & Mixed
& +0.063/3.50
& +0.086/4.10
& +0.081/4.49 \\

$(iii)$ & Pred. FM & FM & Pred. AFM
& +0.126/3.25
& +0.087/4.25
& +0.091/4.74 \\

$(iv)$ & Pred. AFM & Pred. AFM & FM
& +0.144/1.25
& +0.126/1.25
& +0.103/1.00 \\

$(v)$ & FM & FM & FM
& +0.210/5.75
& +0.167/6.62
& +0.169/6.97 \\

\hline\hline
\end{tabular}
\end{table*}

The DOS for $x$ = 0 and 0.5, depicted in Figs. \ref{Fig_DFT}(a)-(b), shows a significant density of states crossing the Fermi level ($E_F$) in the spin-up channels, whereas the spin-down channels exhibit band gaps. This spin polarization is a signature of the HM character of these compounds. On the other hand, a small gap opens in the spin-up channel of $x$ = 1.0, while a large gap is still present in the spin-down channel, confirming this compound as a non-HM and narrow-gap insulating material. Since conventional DFT approaches are known to underestimate band gaps \cite{Perdew2017}, more accurate methods, such as hybrid functionals or $GW$, could provide a more quantitative description of the gap, albeit at a substantially higher computational cost. Although the calculated gap may be sensitive to the choice of the Hubbard parameters and the finite-size representation of chemical disorder, its emergence at $x = 1.0$ is consistent with the experimentally observed insulating transport behavior. Thus, the present calculations provide a microscopic interpretation of the doping-induced evolution
of the electronic structure rather than a quantitative determination of the fundamental band gap.

It is also important to note that the conformation in which the Mn--Mn coupling is predominantly AFM lies closer to the ground state for $x$ = 1.0 than for the other compounds. This may be associated to the increased fraction of Mn$^{3+}$, since the Mn$^{3+}$--Mn$^{3+}$ superexchange interaction is predicted to be AFM \cite{Goodenough,Huang}. Finally, it must be recalled that, although our XAS and magnetometry clearly indicate a Mn$^{4+}$ $\rightarrow$ Mn$^{3+}$ tendency with increasing La content, the multiplet calculations demonstrate Mn$^{3+}$/Mn$^{4+}$ mixed valence state in $x$ = 1.0, from which the presence of some unpercolated regions with FM Mn--Mn coupling, via the double-exchange mechanism, may be anticipated.

\begin{table}[htbp]
\centering
\caption{Comparison between experimental and calculated magnetic moments for the Ca$_{2-x}$La$_x$MnRuO$_6$ series. The DFT+$U$ results correspond to the energetically favored ferrimagnetic configuration (i). The local spin moments of Mn and Ru are given in $\mu_{\mathrm B}$/ion, whereas the total oxygen contribution and the net magnetic moments are expressed in $\mu_{\mathrm B}$/f.u. The standard deviations represent the site-to-site variation of the calculated local spin moments within the SQS supercell.}
\label{tab:magnetic-moments}
\begin{tabular}{lccc}
\hline\hline
Quantity & $x=0$ & $x=0.5$ & $x=1.0$ \\
\hline
$m_S^{\mathrm{Mn}}$ (XMCD)
    & 1.515 & 1.821 & 2.115 \\

$\overline{m}_{\mathrm{Mn}}$ (DFT+$U$)
    & $3.71\pm0.18$
    & $3.93\pm0.16$
    & $4.11\pm0.25$ \\

$\overline{m}_{\mathrm{Ru}}$ (DFT+$U$)
    & $-1.87\pm0.04$
    & $-1.75\pm0.11$
    & $-1.64\pm0.27$ \\

$M_{\mathrm{O}}$ (DFT+$U$)
    & $-0.77$ & $-0.64$ & $-0.48$ \\

$M_{\mathrm{DFT}}$
    & 1.00 & 1.50 & 2.00 \\

$M(5\,\mathrm{T})$ (Exp.)
    & 2.10 & 2.80 & 3.00 \\
\hline\hline
\end{tabular}
\end{table}

A quantitative comparison between the calculated and experimental magnetic moments is presented in Table~\ref{tab:magnetic-moments}. The average Mn spin moment increases from 3.71 to 4.11~$\mu_{\mathrm B}$/ion with increasing La content, whereas the magnitude of the antiparallel Ru moment decreases from 1.87 to 1.64~$\mu_{\mathrm B}$/ion. The evolution of the Mn magnetic moment obtained from DFT is consistent with that derived from the CTMC modeling of the XMCD spectra. Quantitative differences between the two approaches are expected, given the distinct nature of the site-projected DFT spin moments and those derived from the ground-state expectation values of $\langle S_z \rangle$ in the CTMC. In particular, the strong $2p$--$3d$ multiplet interactions and the magnetic dipole contribution associated with the anisotropic spin density of Mn$^{3+}$ ions complicate the quantitative extraction of spin moments, even when charge-transfer multiplet calculations are employed \cite{Kuepper, Teramura,Groot2}. For Ru, a quantitative comparison is precluded by the weak intensity of the experimental dichroic signal.

The calculated net spin moment increases from 1.00 to 2.00~$\mu_{\mathrm B}$/f.u., reproducing the compositional trend observed in the bulk magnetization measurements, although underestimating its absolute values. Notably, the increase in the net moment is not solely associated with the enhancement of the Mn spin moment, but also with the progressive reduction of the compensating spin polarization at the Ru and O sites. In particular, the total oxygen contribution decreases in magnitude from 0.77 to 0.48~$\mu_{\mathrm B}$/f.u., highlighting the involvement of the ligand states in the magnetic compensation. These results reveal a redistribution of spin polarization among the Mn, Ru, and O sublattices upon electron doping. The remaining quantitative discrepancy between the calculated and experimental net moments may reflect orbital contributions, deviations from nominal stoichiometry, and magnetic responses to the applied field that are not captured within the present collinear DFT+$U$ description.

\section{Discussion}

The magnetic and transport properties of perovskite oxides can usually be understood in terms of the exchange interactions between the TM ions, which result from their oxygen-mediated orbital hybridization. In the case of our Ca$_{2-x}$La$_x$MnRuO$6$ series, previous works on similar MnRu-based perovskites have demonstrated that the Ru-$e_g$ levels lie far above $E_F$, leaving the Ru $t_{2g}$ -- Mn $t_{2g}$ and Ru $t_{2g}$ -- Mn $e_g$ interactions as the possible pathways for hybridization \cite{Mishra,PRB2024,Ricciardo}. Here, it is important to stress that, in principle, $t_{2g}$--$e_g$ coupling is forbidden for an ideally cubic perovskite structure. However, it is often found in distorted DPs containing 3$d$-4$d$/5$d$ TM ions, for which significant bending of the B--O--B' bonds allows such orbital hybridization \cite{Ricciardo,PRB2023}.

\begin{figure}
\begin{center}
\includegraphics[width=0.48 \textwidth]{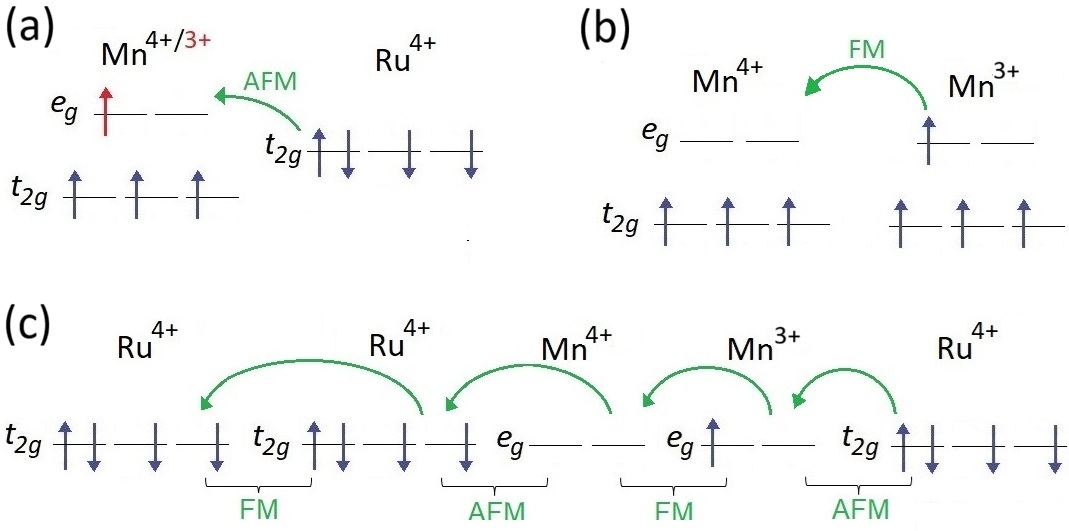}
\end{center}
\caption{Schematic diagram of the mechanisms of hybridization between the TM ions, where Ru $e_g$ orbitals, as well as the intervening O 2$p$ orbitals, were omitted, for simplicity. (a) AFM $e_{g}$--$t_{2g}$ interaction between Mn and Ru, leading to the FIM behavior in the compounds. (b) FM $e_{g}$--$e_{g}$ coupling between mixed-valent Mn.  (c) Scheme of a possible path of spin-polarized electrical transport across the lattice for $x$ = 0 and 0.5 compounds.}
\label{Fig_draw}
\end{figure}

According to the Goodenough-Kanamori-Anderson rules for superexchange interactions between TM ions \cite{Goodenough,Kanamori}, the pseudolinear Ru$^{4+}$ $t_{2g}$ -- Mn$^{3+/4+}$ $t_{2g}$ coupling is predicted to be FM, whereas Ru$^{4+}$ $t_{2g}$ -- Mn$^{3+/4+}$ $e_g$ coupling is expected to be AFM, as illustrated in Fig. \ref{Fig_draw}(a). Our experimental and theoretical results indicate an antiparallel spin arrangement between Mn and Ru, leading us to conclude that the Ru $t_{2g}$ -- Mn $e_g$ interaction is the most relevant hybridization pathway in our system. This provides a framework for understanding the evolution of the magnetic and transport properties of the series in terms of the structural and electronic changes and their impact on the orbital hybridization between the TM ions.

Our XRD data show that $x$ = 0 presents the shortest Mn/Ru--O bond length and the smallest Mn--O--Ru angle. According to the discussion above, these features are beneficial for the Ru $t_{2g}$ -- Mn $e_g$ hybridization pathway, leading to the highest electrical conductivity observed along the series, with the FIM ordering at 206 K resulting from AFM coupling between Mn and Ru. For $x$ = 0.5, the 25\% La$^{3+}$ substitution at the Ca$^{2+}$ site decreases the formal Mn valence, while Ru remains mostly tetravalent. As commonly observed in HM DPs, electron doping at the TM sites tends to strengthen the magnetic coupling up to a certain doping level \cite{Serrate}. Furthermore, the presence of mixed valence on Mn signifies that the Mn--Mn interactions induced by ASD are most likely FM via the double-exchange mechanism, which is not detrimental to magnetic percolation or spin-polarized electron hopping, as illustrated in Figs. \ref{Fig_draw} (b) and (c). Therefore, a significant enhancement of the magnetic ordering temperature ($T_C$ = 291 K) is observed for this sample. On the other hand, the enhanced Coulomb repulsion caused by the increased electron population at the Mn $e_g$ level, together with the longer Mn/Ru--O bond length and larger Mn--O--Ru angle with respect to $x$ = 0, is detrimental to electron hopping via the Ru $t_{2g}$ -- Mn $e_g$ pathway, resulting in decreased electrical conductivity with respect to the pristine compound.

Finally, for $x$ = 1.0, the additional electron results in a predominance of the Mn$^{3+}$ configuration, which is expected to increase the Coulomb repulsion within the Mn 3$d$ levels, as well as promote ASD-induced AFM short-range Mn$^{3+}$--Mn$^{3+}$ interactions. At the same time, the 50\% La-for-Ca substitution results in the largest Mn/Ru--O bond lengths and Mn--O--Ru bond angle across the series, both of which are detrimental to the Ru $t_{2g}$ -- Mn $e_g$ coupling. Furthermore, the SEM images reveal a remarkable decrease in the grain size (GS) for this sample compared with the other compositions, resulting in a larger surface-to-core ratio. Considering that the intergrain regions are highly defective and magnetically frustrated, a significant increase in electrical resistivity, accompanied by a decrease in $T_C$, is expected, consistent with both the experimental observations and theoretical predictions.

\section{Summary}

In summary, the polycrystalline Ca$_{2-x}$La$_x$MnRuO$_6$ samples ($x$ = 0, 0.5, and 1.0) crystallize in the orthorhombic $Pnma$ space group, which implies complete anti-site disorder between Mn and Ru over the $B$-site lattice. The progressive substitution of Ca by La leads to a systematic increase in the unit-cell volume, accompanied by increases in the Mn/Ru--O bond lengths and Mn--O--Ru bond angles. Furthermore, the partial substitution of a divalent by a trivalent element at the A site introduces electron doping into the Mn $e_g$ orbitals, while Ru remains nearly tetravalent across the series. The XMCD and magnetometry results indicate AFM coupling between Mn and Ru, resulting in FIM behavior in all three samples, while ASD-induced Mn--Mn and Ru--Ru interactions are also present. The electrical transport data indicate a tendency to evolve from a wide-bandwidth to a narrow-bandwidth state with increasing La content. The DFT calculations, supported by the magnetic and transport measurements, indicate that the $x$ = 0 and 0.5 compounds exhibit HM character, whereas the $x$ = 1.0 compound is non-HM and exhibits insulating behavior that is also associated with its smaller grain size. The evolution of the magnetotransport properties can be understood in terms of changes in the Ru $t_{2g}$--Mn $e_g$ orbital hybridization arising from variations in the crystal and electronic structures across the series.

\begin{acknowledgements}

This work was supported by the Brazilian funding agencies: Funda\c{c}\~{a}o de Amparo \`{a}  Pesquisa do Estado de Goi\'{a}s (FAPEG) [Grants 202510267000532, 202510267001608, 202610267001174], Funda\c{c}\~{a}o Carlos Chagas Filho de Amparo \`{a} Pesquisa do Estado do Rio de Janeiro (FAPERJ) [Grants E-26/202.798/2019 and E-26/211.291/2021] and Conselho Nacional de Desenvlovimento Cient\'{\i}fico e Tecnol\'{o}gico (CNPq) [Grant 305394/2023-1]. We thank Diamond Light Source for time on beamline I06 under proposal MM29620-1. Furthermore, we are grateful for the HPC resources and computing time supplied by CENAPAD-SP, Cluster Euler CEPID/CeMEAI, and the National Laboratory for Scientific Computing (LNCC/MCTI) via the SDumont supercomputer.

\end{acknowledgements}

\section{Appendix}

Supplementary Material with additional details of the charge transfer multiplet calculations and sum rules calculations for the Mn $L_{2,3}$-edge XMCD can be found online at ???.


\begin{thebibliography}{99}

\bibitem{Parker} J. M. D. Coey, A. E. Berkowitz, Ll. Balcells, F. F. Putris, and F. T. Parker. Magnetoresistance of magnetite, Appl. Phys. Lett. 72, 734-736 (1998).

\bibitem{Yuan} L. Yuan, Y. Ovchenkov, A. Sokolov, C.-S. Yang, B. Doudin, and S. H. Liou. Magnetotransport properties of CrO$_2$ films down to single-grain sizes, J. Appl. Phys. 93, 6850-6852 (2003).


\bibitem{Beliayev} E. Yu. Beliayev, V. A. Horielyi, Yu. A. Kolesnichenko. Magnetotransport properties of CrO$_2$ powder composites, Low Temp. Phys. 47, 355-377 (2021).

\bibitem{Zzaman} M. Zzaman, R. Dawn, J. B. Franklin, A. Kumari, A. Ghosh, S. K. Sahoo, V. K. Verma, R. Shahid, U. K. Goutam, K. Kumar, R. Meena, A. Kandasami \& V. R. Singh. Elevated Transition Temperature of VO$_2$ Thin Films via Cr Doping: A Combined Electrical Transport and Electronic Structure Study,  J. Electron. Mater. 52, 3818-3830 (2023).

\bibitem{Nagaphani} Nagaphani B. Aetukuri, Alexander X. Gray, Marc Drouard, Matteo Cossale, Li Gao, Alexander H. Reid, Roopali Kukreja, Hendrik Ohldag, Catherine A. Jenkins, Elke Arenholz, Kevin P. Roche, Hermann A. D\"{u}rr, Mahesh G. Samant \& Stuart S. P. Parkin. Control of the metal-insulator transition in vanadium dioxide by modifying orbital occupancy, Nat. Phys. 9, 661-666 (2013).


\bibitem{Salamon} Myron B. Salamon and Marcelo Jaime. The physics of manganites: Structure and transport, Rev. Mod. Phys. 73, 583 (2001). 

\bibitem{Kumari} A. Kumari, A. Kandasami, and V.R. Singh. Understanding the electronic phase separation in La$_{0.6}$A$_{0.4}$MnO$_3$ (A=Ca and Sr) thin films at low temperature and high magnetic fields. Appl. Phys. A 131, 685 (2025).

\bibitem{Singh2} V. R. Singh, L. Zhang, A. K. Rajapitamahuni, N. Devries, X. Hong. Nonlinear transport in nanoscale phase separated colossal magnetoresistive oxide thin films, J. Appl. Phys. 116, 033914 (2014).

\bibitem{Serrate} D. Serrate, J. M. De Teresa, and M. R. Ibarra. Double perovskites with ferromagnetism above room temperature, J. Phys.: Condens. Matter \textbf{19} (2007) 023201.

\bibitem{Tokura} K.-I. Kobayashi, T. Kimura, H. Sawada, K. Terakura, and Y. Tokura. Room-temperature magnetoresistance in an oxide material with an ordered double-perovskite structure, Nature \textbf{395} (1998) 677-680.

\bibitem{Kobayashi} K.-I. Kobayashi, T. Kimura, Y. Tomioka, H. Sawada, K. Terakura, Y. Tokura. Intergrain tunneling magnetoresistance in polycrystals of the ordered double perovskite Sr$_2$FeReO$_6$,  Phys. Rev. B \textbf{59} (1999) 11159.

\bibitem{Tang} Q. Tang and X. Zhu. Half-metallic double perovskite oxides: recent developments and future perspectives, J. Mater. Chem. C \textbf{10} (2022) 15301.

\bibitem{Ghosh} Aishwaryo Ghosh, Koushik Pradhan, Anita Halder, Prabuddha Sanyal, Tanusri Saha-Dasgupta. Nontrivial Topology and Anomalous Hall Effect in Half-Metallic Double Perovskites: A Combined Machine Learning and Ab Initio Study, Chem. Mater. 38 (18), 9261-9273 (2026).


\bibitem{Liu} Z. Liu, S. Zhang, X. Wang, X. Ye, S. Qin, X. Shen, D. Lu, J. Dai, Y. Cao, K. Chen, F. Radu, W.-B. Wu, C.-T. Chen, S. Francoual, J. R. L. Mardegan, O. Leupold, L. H. Tjeng, Z. Hu, Y.-f. Yang, Y. Long, Realization of a Half Metal with a Record-High Curie Temperature in Perovskite Oxides, Adv. Mater. 34, 2200626 (2022). 

\bibitem{PRB2024} A. G. Silva, R. B. Pontes, M. Boldrin, L. S. I. Veiga, J. R. Jesus, H. Fabrelli, A. R. C. Gonzaga, E. M. Bittar, and L. Bufai\c{c}al. Near room temperature ferrimagnetism and half-metallicity in disordered Ca$_{1.5}$La$_{0.5}$MnRuO$_6$, Phys. Rev. B \textbf{110} (2024) 144415.

\bibitem{Granado} E. Granado, Q. Huang, J. W. Lynn, J. Gopalakrishnan, and K. Ramesha. Crystal structures and magnetic order of La$_{0.5+\delta}A_{0.5-\delta}$Mn$_{0.5+\epsilon}$Ru$_{0.5-\epsilon}$O$_3$ ($A$=Ca,Sr,Ba): Possible orbital glass ferromagnetic state, Phys. Rev. B \textbf{70}, 214416 (2004).

\bibitem{Lu} C. L. Lu, X. Chen, S. Dong, K. F. Wang, H. L. Cai, and J-M. Liu, D. Li and Z. D. Zhang. Ru-doping-induced ferromagnetism in charge-ordered La$_{0.4}$Ca$_{0.6}$Mn$_{6}$, Phys. Rev. B 79, 245105 (2009).

\bibitem{Pi} Li Pi, A. Maignan, R. Retoux and B. Raveau. Substitution at the Ru site in the itinerant ferromagnet SrRuO$_3$, J. Phys.: Condens. Matter 14, 7391-7398 (2002).

\bibitem{Du} M. F. Liu, Z. Z. Du, Y. L. Xie, X. Li, Z. B. Yan \& J. -M. Liu. Unusual ferromagnetism enhancement in ferromagnetically optimal manganite La$_{0.7-y}$Ca$_{0.3+y}$Mn$_{1-y}$Ru$_y$O$_3$ (0$\leq y \leq$0.3): the role of Mn-Ru $t_{2g}$ super-exchange, Sci. Rep. 5, 9922 (2015).

\bibitem{Ramesha} K. Ramesha, V. Thangadurai, D. Sutar, S. V. Subramanyam, G. N. Subbanna, J. Gopalakrishnan. ALaMnBO$_6$ (A = Ca, Sr, Ba; B = Fe, Ru) double perovskites, Mater. Res. Bull. 35, 559-565 (2000).

\bibitem{Woodward} Patrick M. Woodward, Joshua Goldberger, Matthew W. Stoltzfus, Hank W. Eng, Rebecca A. Ricciardo, Padmam N. Santhosh, Pavel Karen, Arnold R. Moodenbaugh. Electronic, Magnetic, and Structural Properties of Sr$_2$MnRuO$_6$ and LaSrMnRuO$_6$ Double Perovskites, J. Am. Ceram. Soc. 91: 1796-1806 (2008).

\bibitem{Mishra} Rohan Mishra, Jennifer R. Soliz, Patrick M. Woodward, and Wolfgang Windl. Ca$_2$MnRuO$_6$: Magnetic Order Arising from Chemical Chaos, Chem. Mater. \textbf{24}, 14 (2012) 2757-2763.

\bibitem{Harano} T. Harano, G. Shibata, K. Ishigami, Y. Takashashi, V. K. Verma, V. R. Singh, T. Kadono, A. Fujimori, Y. Takeda, T. Okane, Y. Saitoh, H. Yamagami, T. Koide, H. Yamada, A. Sawa, M. Kawasaki, Y. Tokura, and A. Tanaka. Role of doped Ru in coercivity-enhanced La$_{0.6}$Sr0.4MnO$_3$ thin film studied by x-ray magnetic circular dichroism, Appl. Phys. Lett. 102, 222404 (2013).

\bibitem{Shibata} G. Shibata, K. Yoshimatsu, E. Sakai, V. R. Singh, V. K. Verma, K. Ishigami, T. Harano, T. Kadono, Y. Takeda, T. Okane, Y. Saitoh, H. Yamagami, A. Sawa, H. Kumigashira, M. Oshima, T. Koide, and A. Fujimori. Thickness-dependent ferromagnetic metal to paramagnetic insulator transition in La$_{0.6}$Sr0.4MnO$_3$ thin films studied by x-ray magnetic circular dichroism, Phys. Rev. B 89, 235123 (2014).

\bibitem{Jena} S. Jena, M. Zzaman, V.K. Verma, K. Ishigami, G. Shibata, T. Ishikawa, G.f. Li, M. Yamamoto, R. Shahid, T. Koide, A. Fujimori, V.R. Singh. Thickness-dependent electronic and magnetic states of Mn and Co atoms at Mn-rich Co$_2$Mn$_{1.20}$Ge$_{0.38}$/MgO interfaces via soft x-ray magnetic circular dichroism, Physica B 627, 413619 (2022). 

\bibitem{Asakura} D. Asakura, T. Koide, S. Yamamoto, K. Tsuchiya, T. Shioya,K. Amemiya, V. R. Singh, T. Kataoka, Y. Yamazaki, Y. Sakamoto, A. Fujimori, T. Taira and M. Yamamoto. Magnetic states of Mn and Co atoms at Co$_2$MnGe/MgO interfaces seen via soft x-ray magnetic circular dichroism. Phys. Rev. B 82, 184419 (2010).


\bibitem{Martinez} B. Mart\'{\i}nez, J. Navarro, Ll. Balcells and J. Fontcuberta. Electronic transfer in Sr$_2$FeMoO$_6$ perovskites, J. Phys.: Condens. Matter \textbf{12}, 10515 (2000).

\bibitem{Besse} M. Besse, V. Cros, A. Barth\'{e}l\'{e}my, H. Jaffr\`{e}s, J. Vogel, F. Petroff, A. Mirone, A. Tagliaferri, P. Bencok, P. Decorse, P. Berthet4, Z . Szotek, W. M. Temmerman, S. S. Dhesi, N. B. Brookes, A. Rogalev and A. Fert. Experimental evidence of the ferrimagnetic ground state of Sr$_2$FeMoO$_6$ probed by X-ray magnetic circular dichroism, Europhys. Lett. \textbf{60}, 608-614 (2002).

\bibitem{GSAS} A. C. Larson and R. B. Von Dreele. General structure analysis system - GSAS/EXPGUI, Los Alamos National Laboratory Report No. LAUR 86-748, 2000; B. H. Toby. $EXPGUI$, a graphical user interface for $GSAS$, J. Appl. Crystallogr. \textbf{34} (2001) 210.

\bibitem{Hohenberg} P. Hohenberg and W. Kohn. Inhomogeneous Electron Gas, Phys. Rev. B \textbf{136} (1964) 864.

\bibitem{Kohn} W. Kohn and L. Sham. Self-Consistent Equations Including Exchange and Correlation Effects, Phys. Rev. A \textbf{140} (1965) A1133.

\bibitem{Jones2015} R. O. Jones. Density functional theory: Its origins, rise to prominence, and future, Rev. Mod. Phys. \textbf{87} (2015) 897-923.

\bibitem{Kresse} G. Kresse and J. Furthm\"{u}ller. Efficient iterative schemes for ab initio total-energy calculations using a plane-wave basis set, Phys. Rev. B, \textbf{54} (1996) 11169-11186.

\bibitem{Kresse2} G. Kresse and J. Furthm\"{u}ller. Efficiency of ab-initio total energy calculations for metals and semiconductors using a plane-wave basis set, Comput. Mater. Sci.  \textbf{6} (1996) 15-50 .

\bibitem{Kresse3} G. Kresse and D. Joubert. From ultrasoft pseudopotentials to the projector augmented-wave method, Phys. Rev. B \textbf{59}, 1758 (1999).
 
\bibitem{Perdew} J. P. Perdew, K. Burke, and  M. Ernzerhof. Generalized Gradient Approximation Made Simple, Phys. Rev. Lett. \textbf{77} (1996) 3865-3868.

\bibitem{Monkhorst} H. J. Monkhorst and J. D. Pack. Special points for brillouin-zone integrations, Phys. Rev. B \textbf{13} (1976) 51885192.

\bibitem{Wei} S.-H. Wei, L. G. Ferreira, James E. Bernard, and Alex Zunger. Electronic properties of random alloys: Special quasirandom structures, Phys. Rev. B \textbf{42} (1990) 9622 .

\bibitem{Walle} A. van de Walle, M. Asta, G. Ceder. The Alloy Theoretic Automated Toolkit: A user guide, Calphad \textbf{26} (2002) 539.

\bibitem{Walle2009} A. van de Walle. Multicomponent multisublattice alloys, nonconfigurational entropy and other additions to the Alloy Theoretic Automated Toolkit, Calphad \textbf{33} (2009) 266-278.

\bibitem{Anisimov} V. I. Anisimov, J. Zaanen, O. K. Andersen. Band theory and Mott insulators: Hubbard U instead of Stoner I, Phys. Rev. B \textbf{44} (1991) 943.

\bibitem{Dudarev} S. L. Dudarev, G. A. Botton, S. Y. Savrasov, C. J. Humphreys, A. P. Sutton. Electron-energy-loss spectra and the structural stability of nickel oxide: An LSDA+U study, Phys. Rev. B  \textbf{57} (1998) 1505.


\bibitem{Ricciardo} Rebecca A. Ricciardo, Heather L. Cuthbert, Patrick M. Woodward, Qingdi Zhou, Brendan J. Kennedy, Zhaoming Zhang, Maxim Avdeev, and Ling-Yun Jang. Structure and Properties of Sr$_{1-x}$Ca$_x$Mn$_{0.5}$Ru$_{0.5}$O$_3$ Perovskites: Using Chemical Pressure to Control Mn/Ru Mixed Valency, Chem. Mater. \textbf{22}, 11 (2010) 3369-3382.

\bibitem{King} Graham King, Rebecca A. Ricciardo, Jennifer R. Soliz, Patrick M. Woodward, and Anna Llobet. Linking local structure and properties in perovskites containing equal concentrations of manganese and ruthenium, Phys. Rev. B \textbf{83} (2011) 134123 .

\bibitem{Shannon} R. D. Shannon. Revised effective ionic radii and systematic studies of interatomic distances in halides and chalcogenides, Acta Cryst. \textbf{A32} (1976) 751.

\bibitem{Sami} S. Vasala and M. Karppinen. $A_{2}B'B''O_{6}$ perovskites: A review,  Prog. Solid State Chem. \textbf{43}, 1 (2015).

\bibitem{Terai} K. Terai, K. Yoshii, Y. Takeda, S. I. Fujimori, Y. Saitoh, K. Ohwada, T. Inami, T. Okane, M. Arita, K. Shimada, H. Namatame, M. Taniguchi, K. Kobayashi, M. Kobayashi, and A. Fujimori. X-ray magnetic circular dichroism and photoemission studies of ferromagnetism in CaMn$_{1-x}$Ru$_x$O$_3$ thin films, Phys. Rev. B \textbf{77}, 115128 (2008).

\bibitem{Burnus} T. Burnus, Z. Hu, H. H. Hsieh, V. L. J. Joly, P. A. Joy, M. W. Haverkort, Hua Wu, A. Tanaka, H.-J. Lin, C. T. Chen, and L. H. Tjeng. Local electronic structure and magnetic properties of LaMn$_{0.5}$Co$_{0.5}$O$_3$ studied by x-ray absorption and magnetic circular dichroism spectroscopy, Phys. Rev. B \textbf{77}, 125124 (2008).

\bibitem{Coutrim} L. T. Coutrim, D. Rigitano, C. Macchiutti, T. J. A. Mori, R. Lora-Serrano, E. Granado, E. Sadrollahi, F. J. Litterst, M. B. Fontes, E. Baggio-Saitovitch, E. M. Bittar, and L. Bufai\c{c}al. Zero-field-cooled exchange bias effect in phase-segregated La$_{2-x}A_x$CoMnO$_{6-\delta}$ ($A$=Ba,Ca,Sr;$x$=0,0.5), Phys. Rev. B \textbf{100}, 054428 (2019).

\bibitem{Koide} T. Koide, H. Miyauchi, J. Okamoto, T. Shidara, T. Sekine, T. Saitoh, A. Fujimori, H. Fukutani, M. Takano, and Y. Takeda. Close Correlation between the Magnetic Moments, Lattice Distortions, and Hybridization in LaMnO$_3$ and La$_{1-x}$Sr$_x$MnO$_{3+\delta}$: Doping-Dependent Magnetic Circular X-Ray Dichroism Study, Phys. Rev. Lett. \textbf{87}, 246404 (2001).

\bibitem{Kuepper} K. Kuepper, M. Raekers, C. Taubitz, M. Uhlarz, C. Piamonteze, F. M. F. de Groot, E. Arenholz, V. R. Galakhov, Ya M. Mukovskii and M. Neumann. The x-ray magnetic circular dichroism spin sum rule for 3d$^4$ systems: Mn$^{3+}$ ions in colossal magnetoresistance manganites, J. Phys.: Condens. Matter \textbf{24}, 435602 (2012).

\bibitem{Thole} B. T. Thole, P. Carra, F. Sette, and G. van der Laan. X-Ray Circular Dichroism as a Probe of Orbital Magnetization, Phys. Rev. Lett. \textbf{68}, 1943 (1992).

\bibitem{Carra} P. Carra, B. T. Thole, M. Altarelli, and X. Wang. X-Ray Circular Dichroism and Local Magnetic Fields, Phys. Rev. Lett. \textbf{70}, 694 (1993).

\bibitem{Teramura} Y. Teramura, A. Tanaka, and T. Jo. Effect of Coulomb Interaction on the X-Ray Magnetic Circular Dichroism Spin Sum Rule in 3$d$ Transition Elements, J. Phys. Soc. Jpn. \textbf{65}, 1053 (1996).

\bibitem{Groot2} C. Piamonteze, P. Miedema, and F. M. F. de Groot. Accuracy of the spin sum rule in XMCD for the transition-metal $L$ edges from manganese to copper, Phys. Rev. B \textbf{80}, 184410 (2009).

\bibitem{Goering} E. Goering, S. Gold, and A. Bayer. Ground-State-Moment-Analysis: A quantitative tool for X-ray magnetic circular dichroism analysis for $3d$ transition metals, Appl. Phys. A \textbf{78}, 855-865 (2004).

\bibitem{Kim} Sangwon Kim, Ronald I. Dass, John B. Goodenough. Interatomic versus intraatomic Ru interactions in perovskites, J. Solid State Chem. 181, 2989-2993 (2008).

\bibitem{Trokiner} A. Trokiner, S. Verkhovskii, A. Yakubovskii, A. Gerashenko, P. Monod, K. Kumagai, K. Mikhalev, A. Buzlukov, Z. Litvinova, O. Gorbenko, A. Kaul, and M. Kartavtzeva. Magnetic polarons in antiferromagnetic CaMnO$_{3-x}$ ($x$ $<$ 0.01) probed by $^{17}$O NMR, Phys. Rev. B \textbf{79}, 214414 (2009).

\bibitem{Navarro} J. Navarro, C. Frontera, Ll. Balcells, B. Mart\'{\i}nez, and J. Fontcuberta. Raising the Curie temperature in Sr$_2$FeMoO$_6$ double perovskites by electron doping, Phys. Rev. B \textbf{64} (2001) 092411.

\bibitem{Blasco} J. Blasco, J. A. Rodr\'{\i}guez-Velamaz\'{a}n, C. Ritter, J. Ses\'{e}, J. Stankiewicz, J. Herrero-Mart\'{\i}n. Electron doping effects on Sr$_2$FeReO$_6$, Solid State Sci. \textbf{11} (2009) 1535-1541. 

\bibitem{Ashcroft} N. W. Ashcroft and N. D. Mermin, \textit{Solid State Physics} (Cengage Learning, New York, 2011).

\bibitem{Sanchez} D. S\'{a}nchez, J. A. Alonso, M. Garc\'{\i}a-Hern\'{a}ndez, M. J. Mart\'{\i}nez-Lope, J. L. Mart\'{\i}nez, and Anders Mellerg\r{a}rd. Origin of neutron magnetic scattering in antisite-disordered Sr$_2$FeMoO$_6$ double perovskites, Phys. Rev. B \textbf{65}, 104426 (2002).

\bibitem{Kapusta} Cz. Kapusta, P. C. Riedi, D. Zajac, M. Sikora, J. M. De Teresa, L. Morellon, M. R. Ibarra. NMR study of double perovskite Sr$_2$FeMoO$_6$, J. Magn. Magn. Mater. \textbf{242-245}, 701-703 (2002).

\bibitem{Kang} Xun Kang, Ryuta Ishikawa, Alexei A. Belik, Yoshihiro Tsujimoto, Masao Arai, Satoshi Kawata, Kazunari Yamaura. Cd$_2$FeReO$_6$: A High-$T_C$ Double Perovskite Oxide with Remarkable Tunneling Magnetoresistance, Inorg. Chem. 62 (45), 18474-18484 (2023).

\bibitem{Zhao} Qing Zhao, Min Liu, Jianhong Dai, Hongshan Deng, Yunyu Yin, Long Zhou, Junye Yang, Zhiwei Hu, Stefano Agrestini, Kai Chen, Eric Pellegrin, Manuel Valvidares, Lucie Nataf, François Baudelet, L. H. Tjeng, Yi-feng Yang, Changqing Jin, Youwen Long. High-Pressure Synthesis and Ferrimagnetic Ordering of the B‑Site-Ordered Cubic Perovskite Pb$_2$FeOsO$_6$, Inorg. Chem. 55 (19): 9816-9821 (2016).

\bibitem{Rodgers} J. A. Rodgers, A. J. Williams, M. J. Martinez-Lope, J. A. Alonso, and J. P. Attfield. Magnetic Order from Cation Disorder in SrCr$_x$Ru$_{1-x}$O$_3$ Perovskite Oxides, Chem. Mater. 20, 4797-4799 (2008).


\bibitem{PRB2020} L. Bufai\c{c}al, E. Sadrollahi, F. J. Litterst, D. Rigitano, E. Granado, L. T. Coutrim, E. B. Ara\'{u}jo, M. B. Fontes, E. Baggio-Saitovitch, and E. M. Bittar. Effect of structural and magnetic disorder on the 3$d$-5$d$ exchange interactions in La$_{2-x}$Ca$_{x}$CoIrO$_{6}$, Phys. Rev. B \textbf{102}, 024436 (2020).


\bibitem{Ritter} D. Serrate, J. M. De Teresa, J. Blasco, M. R. Ibarra, L. Morell\'{o}n, C. Ritter. Large low-field magnetoresistance and $T_C$ in polycrystalline (Ba$_{0.8}$Sr$_{0.2}$)$_{2-x}$La$_x$FeMoO$_6$ double perovskites, Appl. Phys. Lett. \textbf{80}, 4573-4575 (2002).

\bibitem{Marest} J. Gopalakrishnan, A. Chattopadhyay, S. B. Ogale, T. Venkatesan, R. L. Greene, A. J. Millis, K. Ramesha, B. Hannoyer, and G. Marest. Metallic and nonmetallic double perovskites: A case study of $A_2$FeReO$_6$ ($A$ = Ca, Sr, Ba), Phys. Rev. B \textbf{62}, 9538 (2000).


\bibitem{Hong} L. Zhang, H. J. Gardner, X. G. Chen, V. R. Singh and X. Hong. Strain induced modulation of the correlated transport in epitaxial Sm$_{0.5}$Nd$_{0.5}$NiO$_3$ thin films,  J. Phys.: Condens. Matter 27, 132201 (2015).

\bibitem{Kumar} Arun Kumar, S. Leelashree, and P. N. Santhosh. B-site disorder induced cluster glass and magnetoresistance behaviors in LaSrMnRuO$_6$ double perovskite, Phys. Rev. B 114, 194419 (2026).

\bibitem{Mott} N. F.Mott. Conduction in non-crystalline materials, Philos. Mag. 19(160), 835-852 (1969).


\bibitem{Mercone} S. Mercone, A. Wahl, Ch. Simon, and C. Martin. Nonlinear electrical response in a non-charge-ordered manganite: Pr$_{0.8}$Ca$_{0.2}$MnO$_3$, Phys. Rev. B 65, 214428 (2002).

\bibitem{Brice} Brice Kengni-Zanguim, Lo\"{i}c Joly, Fabrice Scheurer, Philippe Ohresser, Jean-Fran\c{c}ois Dayen, Corinne Ulhaq-Bouillet, Joseph Uzan, Bohdan Kundys, Hicham Majjad, and David Halley. Magnetic phase and magneto-resistive effects in vanadium oxide epitaxial nanoclusters, Appl. Phys. Lett. 116, 042404 (2020).

\bibitem{Casais} N. Bi\v{s}kup, A. de Andr\'{e}s, I. M. Ochando, and M. T. Casais. Nonlinear electrical characteristics of the low-bandwidth manganites $R_{1-x}\mathrm{Ca}_x\mathrm{MnO}_3$ ($R = \mathrm{Pr, Nd, Ho, Er}$; $x = 0.3$--$0.5$), Phys. Rev. B \textbf{73}, 184404 (2006).


\bibitem{Perdew2017} J. P. Perdew, W. Yang, K. Burke, Z. Yang, E. K. U. Gross, M. Scheffler, G. E. Scuseria, T. M. Henderson, I. Y. Zhang, A. Ruzsinszky, H. Peng, J. Sun, E. Trushin, and A. G\"{o}rling. Understanding band gaps of solids in generalized Kohn–Sham theory, Proc. Natl. Acad. Sci. U.S.A. \textbf{114} (2017) 2801-2806.

\bibitem{Goodenough} J. B. Goodenough, A. Wold, R. J. Arnott, and N.Menyuk. Relationship between crystal symmetry and magnetic properties of ionic compounds containing Mn$^{3+}$, Phys. Rev. \textbf{124}, 373 (1961).

\bibitem{Huang} Q. Huang, A. Santoro, J. W. Lynn, R. W. Erwin, J. A. Borchers, J. L. Peng, K. Ghosh, and R. L. Greene. Structure and magnetic order in La$_{1-x}$Ca$_x$MnO$_3$ (0 $< x <$ $\sim$0.33), Phys. Rev. B \textbf{58} (1998) 2684.

\bibitem{PRB2023} J. R. L. Mardegan, L. S. I. Veiga, T. Pohlmann, S. S. Dhesi, S. Francoual, J. R. Jesus, C. Macchiutti, E. M. Bittar, and L. Bufai\c{c}al. 3$d$ and 5$d$ electronic structures and orbital hybridization in Ba- and Ca-doped La$_2$CoIrO$_6$ double perovskites, Phys. Rev. B \textbf{107} (2023) 214427.

\bibitem{Kanamori} J. Kanamori. Superexchange interaction and symmetry properties of electron orbitals, J. Phys. Chem. Solids \textbf{10} (1959) 87.

\end{thebibliography}
\end{document}